\documentclass[11pt]{article}
\usepackage[margin=1in]{geometry}
\usepackage[T1]{fontenc}
\usepackage{lmodern}
\usepackage{amsmath,amssymb,amsthm,mathtools}
\usepackage[noend]{algpseudocode}
\usepackage{enumitem,booktabs,array,microtype}
\usepackage[hidelinks]{hyperref}
\usepackage{fancyhdr}
\setlist{itemsep=2pt,topsep=4pt,leftmargin=*}
\newtheorem{theorem}{Theorem}[section]
\newtheorem{lemma}[theorem]{Lemma}
\newtheorem{proposition}[theorem]{Proposition}
\newtheorem{corollary}[theorem]{Corollary}
\theoremstyle{definition}
\newtheorem{definition}[theorem]{Definition}
\theoremstyle{remark}
\newtheorem{remark}[theorem]{Remark}
\newcounter{procedure}
\newenvironment{procedure}[1]{\par\addvspace{9pt}\noindent\begin{minipage}{\linewidth}\refstepcounter{procedure}\noindent\hrulefill\par\nopagebreak\noindent\textbf{Algorithm \theprocedure. #1}\par\nopagebreak\smallskip\begingroup\small}{\par\endgroup\noindent\hrulefill\par\end{minipage}\par\addvspace{9pt}}
\newcommand{\HH}{\mathcal H}
\newcommand{\LL}{\mathcal L}
\newcommand{\EE}{\mathcal E}
\newcommand{\CC}{\mathcal C}
\newcommand{\Tr}{\operatorname{Tr}}
\newcommand{\Min}{\operatorname{Min}}

\newcommand{\dom}{\operatorname{dom}}

\newcommand{\ceil}[1]{\left\lceil #1\right\rceil}
\newcommand{\floor}[1]{\left\lfloor #1\right\rfloor}
\newcommand{\one}{\mathbf 1}
\newcommand{\Complete}{\textnormal{\textsc{Complete}}}
\newcommand{\Explore}{\textnormal{\textsc{Explore}}}
\newcommand{\Search}{\textnormal{\textsc{Duality}}}
\newcommand{\SearchTwo}{\textnormal{\textsc{Duality}}_2}
\newcommand{\ExploreTwo}{\textnormal{\textsc{Explore}}_2}
\newcommand{\UpdateTwo}{\textnormal{\textsc{Update}}_2}
\title{Monotone Boolean Duality Testing in $N^{O(\sqrt{\log N/\log\log N})}$ Time}
\author{
  Khaled Elbassioni\textsuperscript{1}\quad
  Rishikesh Gajjala\textsuperscript{2}\quad
  Saurabh Ray\textsuperscript{3,4}\\[0.5em]
  \small\textsuperscript{1} Khalifa University of Science and Technology,
  Abu Dhabi, United Arab Emirates\\
  \small\textsuperscript{2} Pramaana Labs, California, USA\\
  \small\textsuperscript{3} Division of Science, New York University Abu Dhabi, United Arab Emirates\\
  \small\textsuperscript{4} Center for Quantum and Topological Systems, NYUAD Research Institute, United Arab Emirates
}
\date{}
\begin{document}
\maketitle

\begin{abstract}
We give a deterministic algorithm for testing duality of
two monotone Boolean functions given by irredundant positive
CNFs on $n$ variables, using
$2^{O((\log\mu)^{3/2}/\sqrt{\log\log\mu})}(n+1)^{O(1)}$
bit operations and polynomial space, asymptotically as
$\mu\to\infty$, where $\mu$ is two plus the total number
of clauses. On nondual inputs it returns a distinguishing
assignment. Nonduality also admits certificates of
$O((\log\mu)^{3/2}/\sqrt{\log\log\mu})$ bits with a
deterministic polynomial-time verifier.
\end{abstract}

\section{Definitions and input representations}\label{sec:prelim}

\subsection{Hypergraphs and Monotone Boolean duality }\label{subsec:basic}

Let $U_0$ be a finite ground set equipped with a fixed vertex
order. A Boolean function $f:\{0,1\}^{U_0}\to\{0,1\}$ is
\emph{monotone} if $x\le y$ coordinatewise implies
$f(x)\le f(y)$.
For an integer $m\ge0$, write $[m]=\{1,\ldots,m\}$,
with $[0]=\varnothing$.

A hypergraph on $U_0$ is a finite family of subsets of
$U_0$, called its \emph{edges}. For a finite family
$\mathcal A$, let $\Min(\mathcal A)$ denote its
inclusion-minimal members, with repetitions removed.
A hypergraph $\mathcal A$ is \emph{reduced} if
$\mathcal A=\Min(\mathcal A)$.
A \emph{transversal} of $\mathcal A$ is a set
$X\subseteq U_0$ meeting every edge of $\mathcal A$.
Write $\Tr(\mathcal A)$ for the family of its
inclusion-minimal transversals.

Two monotone Boolean functions $f,g$ are \emph{dual} if
$f(x)=1-g(\bar x)$ for every $x\in\{0,1\}^{U_0}$, where
$\bar x_u=1-x_u$ for each $u\in U_0$.
In a positive conjunctive normal form (CNF), each clause
is a disjunction of unnegated variables and is represented
by its set of variables. Thus the input hypergraphs
$\HH,\LL$ represent the functions
\[
 f_{\HH}(x):=\bigwedge_{E\in\HH}\bigvee_{u\in E}x_u,
 \qquad
 g_{\LL}(x):=\bigwedge_{T\in\LL}\bigvee_{u\in T}x_u.
\]
The dual of $f_{\HH}$ is
\[
 f_{\HH}^{d}(x)
 :=1-f_{\HH}(\bar x)
 =\bigvee_{E\in\HH}\bigwedge_{u\in E}x_u.
\]
Duality testing asks whether $g_{\LL}=f_{\HH}^{d}$.
For reduced input hypergraphs, this is equivalent to
\begin{equation}\label{eq:equivalences}
 \LL=\Tr(\HH),
 \quad\text{equivalently}\quad
 \HH=\Tr(\LL).
\end{equation}
The second equivalence follows from the blocker identity
$\Tr(\Tr(\mathcal A))=\mathcal A$ for reduced
$\mathcal A$. We call a pair satisfying these conditions
\emph{dual}.

Empty families and empty edges are allowed. Empty
conjunctions have value one, and empty disjunctions have
value zero, consistently with
\[
 \Tr(\varnothing)=\{\varnothing\},
 \qquad
 \Tr(\{\varnothing\})=\varnothing.
\]

A set $X\subseteq U_0$ is identified with the assignment
whose one coordinates are exactly $X$; denote its incidence
vector by $\one_X$. A \emph{nonduality witness} is a support
$X$ for which exactly one of the following holds:
\begin{equation}\label{eq:witness}
 X\text{ meets every }E\in\HH;
 \qquad X\text{ contains some }T\in\LL.
\end{equation}
These two conditions define upward-closed families with
minimal members $\Tr(\HH)$ and $\LL$, respectively.
They therefore agree for every $X$ exactly when the pair
is dual. This also justifies checking witnesses directly
against the two original edge lists.

\subsection{Input size, computational model, and the result}\label{sec:intro}
An \emph{incidence} is a pair consisting of an edge and one of its vertices. We use the explicit incidence size
\begin{equation}\label{eq:size}
 N=2+|U_0|+\sum_{E\in\HH}(1+|E|)+\sum_{T\in\LL}(1+|T|).
\end{equation}
To separate the dependence on variables and input edges, set
\begin{equation}\label{eq:edge-count-size}
 n:=|U_0|,\qquad \mu:=2+|\HH|+|\LL|.
\end{equation}
All logarithms are to base two unless $\ln$ is written. We use the bit model: arithmetic costs are measured in elementary bit operations, and stored integers are represented in binary. A nonnegative integer $M$ requires $\max\{1,\ceil{\log(M+1)}\}$ bits. 
Set
\begin{equation}\label{eq:Phi}
 \Phi(N)=(\log N)^{3/2}\qquad(N\ge2).
\end{equation}
For $x\ge2$, also define the stronger time scale
\begin{equation}\label{ii:scale}
 \Phi_2(x):=\frac{(\log x)^{3/2}}
                  {\sqrt{\max\{1,\log\log x\}}}.
\end{equation}
The maximum defines the expression at small inputs;
as $x\to\infty$ it is
$(\log x)^{3/2}/\sqrt{\log\log x}$.

\begin{theorem}[Main result]\label{thm:main}
For two reduced input hypergraphs $\HH,\LL$ on $U_0$,
duality can be tested deterministically in
\[
 2^{O(\Phi_2(\mu))}(n+1)^{O(1)}
 \le 2^{O(\Phi_2(N))}
\]
bit operations using $O(N^3\log(N+2))$ working bits.
As $N\to\infty$, its running-time bound is
\[
 N^{O(\sqrt{\log N/\log\log N})}.
\]
On nondual inputs the algorithm returns a distinguishing
assignment.

Every nondual input has a certificate of
$O(\Phi_2(\mu))$ bits accepted by a deterministic
verifier running in polynomial time in $N$ and using
$O(N^2\log(N+2))$ working bits. No certificate is
accepted on a dual input, and every accepting verification
reconstructs a distinguishing assignment.
\end{theorem}

The bound above improves on the bound of Fredman and Khachiyan~\cite{FK96}, who gave a deterministic
duality test with running time
$N^{O(\log N/\log\log N)}$. Kobayashi, Kurita and Wasa~\cite{KKW26}
reduce an $m$-variable 3SAT instance to nonduality in time
and size $2^{O(m^{2/3}(\log m)^{1/3})}$, even with
$\LL\subseteq\Tr(\HH)$. Their reduction implies that a duality testing
algorithm using $N^{o(\sqrt{\log N/\log\log N})}$ time
would give a $2^{o(m)}$-time algorithm for 3SAT.
This implication is unconditional. The stronger time scale
in Theorem~\ref{thm:main} is attained from a simpler one-phase search using the
same hypergraph representation, completion tests, and private-edge arguments. The second phase supplies a
factor $\sqrt{\log\log\mu}$ saving in the exponent
over the one-phase bound, while retaining polynomial
space. The short histories used in the running-time
analysis also yield the nonduality certificates in
Theorem~\ref{thm:main}; their verifier checks one
nominated completion rather than running the search.

For the conditional comparison, we use the \emph{Weak
Exponential Time Hypothesis} (Weak ETH) in the following
sense~\cite{SH26}: for every fixed
$0<\delta<1$, 3SAT on $m$ variables has no deterministic
algorithm taking $2^{O(m^{1-\delta})}$ time, up to a
polynomial factor in the explicit formula length. The same
convention applies to the 3SAT time bounds above; repeated
clauses can first be removed, leaving $O(m^3)$ distinct clauses.
Under this hypothesis, for every fixed
$0<\varepsilon<1/2$, duality cannot be tested in
\[
 N^{O((\log N)^{1/2-\varepsilon})}
 =2^{O((\log N)^{3/2-\varepsilon})}
\]
time. Indeed, composing such an algorithm with the
reduction gives, including the construction cost,
\[
 2^{O\!\left(m^{1-2\varepsilon/3}
                    (\log m)^{1/2-\varepsilon/3}\right)}
 =2^{O(m^{1-\varepsilon/3})},
\]
contradicting Weak ETH with $\delta=\varepsilon/3$.
Thus the power $1/2$ of $\log N$ in the exponent
of $N$ is optimal under Weak ETH. This does not establish
optimality of the $\log\log N$ factors, and no complexity
assumption is used in our algorithm or its proof.

Elbassioni~\cite{Elb26} proves unconditional recursive-call
lower bounds $N^{\Omega(\log N)}$ for the original
Fredman--Khachiyan Algorithm~A and
$N^{\Omega(\sqrt{\log N/\log\log N})}$ for their
Algorithm~B. The argument for Algorithm~A also applies
to a broader class of two-child variable-restriction
searches subject to bounds on the decision-tree complexity
of terminal subproblems. Our searches test child completions
before enforcing collection and budget restrictions.
The one-phase search invokes at most one recursive child;
the two-phase search can invoke two, but its collection
restrictions can also permit only one. A collection conflict
or budget return need not supply the terminal decision-tree
bound required by that class. Thus those restrictions
do not describe the present searches; the lower bounds
are not lower bounds for unrestricted duality testing.

\subsection{Idea and organization}
After preprocessing, a witness is a set meeting every
$\HH$-edge and containing no $\LL$-edge; such a set is
called a gap. We process the occurring variables in a fixed
order. At every step a weighted vote determines a preferred
bit; assigning its opposite is called a departure. The
voting pool uses deterministic multiplicative
updates~\cite{AHK12}.

On a departure, the update doubles the weight of each partial
predictor specifying the assigned bit, sets to zero the
weights of predictors specifying its opposite, and leaves
unspecified predictors unchanged. This rewards predictors
supporting the chosen departure and increases their influence
on later preferences. The assigned bit receives at most half
the total weighted vote, so the update cannot increase the
total voting weight. Two biased auxiliary predictors, one
favoring zero and the other favoring one, control departures
assigning the same value. If such departures greatly
outnumber those assigning the opposite value, the
corresponding auxiliary predictor accumulates large weight.
The private-edge argument bounds the less frequent type of
departure; the total-weight bound then bounds the more
frequent type as well.

For the analysis, we follow the preferred bit whenever a gap
extension still exists. Every departure on this canonical
feasible path is therefore forced. Private input edges
witnessing these forced choices imply that the path has
fewer than $8B$ departures, where $B=O(\log N)$.
When a completion test fails, any set of at most $t$ departure
coordinates all assigned the same bit can be specified by
one partial predictor agreeing with the entire prefix.
Grouping the departures separately according to their
assigned bits therefore covers all departures using
$O(B/t)$ predictors.

The overall algorithm enumerates these small predictor
collections. For each collection it follows a single
recursive path: take the bit specified by the collection,
if any, and otherwise take the preference. A conflict or a
departure-budget violation ends that search. Both child
completions are tested before these restrictions are
enforced. This order lets the algorithm find a first
successful completion using a collection describing only
its parent. The covering collection makes the recursion
reach that parent, unless it finds a gap earlier; this is
the reachability assertion proved below.

There are $2^{O(B+B^2/t)}$ collections and at most $v+1$
invoked calls per collection, where $v$ is the number of
occurring variables and $\log(v+1)=O(B)$. Each call's
completion tests take $2^{O(Bt)}N^{O(1)}$ bit operations.
Taking $t=\lceil\sqrt B\rceil$ gives the stated
$2^{O(B^{3/2})}N^{O(1)}$ bound. This gives the
one-phase algorithm proved first below.

The refined algorithm in Section~\ref{ii:intro} adds an
independent classification pool and switches to a mixture
of full predictors from the input edges. Classification
provides a small, informative set of departures at the
switch; a log-loss argument then controls the remaining
search. This reduces the number of departures requiring
grouped descriptions from $O(B)$ to $O(B/\log B)$,
allowing $t_\star=\Theta(\sqrt{B/\log B})$ and yielding
the main theorem's saving. Sections~\ref{sec:space}
and~\ref{sec:limited} establish the explicit space bound
and extract a polynomial-time verifier from the same
short descriptions. Thus the simpler algorithm supplies
the common structural foundation for the full result.

\section{Preprocessing, prefixes, and partial assignments}\label{subsec:preprocessing}

\subsection{Empty cases and the intersection condition}

Theorem~\ref{thm:main} assumes that the input families are
reduced. In the Boolean formulation this is without loss
of generality: removing a repeated or redundant conjunct
does not change the represented function. More generally,
replacing a family by its inclusion-minimal members
preserves both the sets meeting every edge and the sets
containing an edge; pairwise containment tests compute
this reduction in polynomial time. The literal equalities
in~\eqref{eq:equivalences} concern the reduced families.

The empty cases are immediate from the transversal
conventions: if $\HH=\varnothing$, the pair is dual exactly
when $\LL=\{\varnothing\}$; if $\HH=\{\varnothing\}$,
it is dual exactly when $\LL=\varnothing$. In every other
case, $\LL=\varnothing$ or $\LL=\{\varnothing\}$ makes the
pair nondual. In the nondual empty cases, at least one of
$X=\varnothing,U_0$ satisfies~\eqref{eq:witness}; test these
two supports and return the first witness. These tests also
cover $U_0=\varnothing$.

After these tests pass, both families are nonempty and have only nonempty edges. Test the \emph{intersection condition}
\begin{equation}\label{eq:intersection}
 E\cap T\ne\varnothing\qquad(E\in\HH,\ T\in\LL).
\end{equation}
A disjoint pair gives the witness $X=T$: it contains
an edge of $\LL$ and misses an edge of $\HH$. If the
intersection condition holds, every set containing a
$\LL$-edge meets every $\HH$-edge. Thus this direction of
the implication between the two conditions in~\eqref{eq:witness}
holds automatically.

\begin{definition}[Gap]\label{def:gap}
A set $X$ is a \emph{gap} for $(\HH,\LL)$ if
\begin{equation}\label{eq:gap}
 E\cap X\ne\varnothing\quad\text{for every }E\in\HH,
 \qquad T\nsubseteq X\quad\text{for every }T\in\LL.
\end{equation}
\end{definition}
Once~\eqref{eq:intersection} holds, gaps are exactly the
remaining nonduality witnesses. Checking~\eqref{eq:gap}
requires only scans of the explicit edges, not construction
of $\Tr(\HH)$.

\subsection{Edge-size tests}\label{subsec:edge-size}
Write $h=|\HH|$ and $\ell=|\LL|$. The preceding tests
leave $h,\ell\ge1$ and a reduced pair satisfying
\eqref{eq:intersection}.
Test the necessary size conditions
\begin{equation}\label{eq:edge-size-tests}
 |E|\le\ell\quad(E\in\HH),\qquad
 |T|\le h\quad(T\in\LL).
\end{equation}
Failure gives a gap by the following constructive argument.
Scan $\LL$ first and then $\HH$, in their fixed input orders, and choose vertices in the fixed vertex order.
Return the first witness found; these rules are deterministic.

If $T\in\LL$ has $|T|>h$, choose a vertex of
$E\cap T$ for each $E\in\HH$ (taking the first in the fixed order), and collect these vertices
in $Y$. Then $Y$ meets every $\HH$-edge and
$|Y|\le h<|T|$, so $Y\subsetneq T$.
No $T'\in\LL$ is contained in $Y$, since that would give
$T'\subsetneq T$, contrary to reduction of $\LL$.
Thus $Y$ is a gap.

If $E\in\HH$ has $|E|>\ell$, choose the first vertex of
$E\cap T$ for each $T\in\LL$, obtaining a set $Y$
with $Y\subsetneq E$ that meets every $\LL$-edge.
Set $X=U_0\setminus Y$. No $\LL$-edge is contained in
$X$. If an $\HH$-edge $E'$ missed $X$, then
$E'\subseteq Y\subsetneq E$, contradicting reduction of
$\HH$. Hence $X$ is a gap.  Return \(Y\) in the first case and Return \(X\) in the second.

If both tests pass, the total incidence count $I$ satisfies
\begin{equation}\label{eq:bounded-incidences}
 I:=\sum_{E\in\HH}|E|+\sum_{T\in\LL}|T|
 \le2h\ell.
\end{equation}
In particular, at most $2h\ell$ vertices occur in the pair.
The tests and witness construction require only polynomially
many operations on the explicit input. No edge is changed
when these tests pass.

\subsection{The active universe and prefixes}
After preliminary tests have passed, define the \emph{active universe}
\[
 U=\bigcup_{E\in\HH}E\ \cup\ \bigcup_{T\in\LL}T,
 \qquad v=|U|.
\]
These are exactly the variables occurring in the input edges. Vertices in $U_0\setminus U$ occur in neither edge family. Restrict the fixed input order to $U$, denoting it $u_1,\ldots,u_v$. When using a position as a set element below, we identify $u_r$ with its index $r$. We extend any returned assignment by zero outside $U$. The incidence parameter $N$ continues to refer to the original input size. In the remaining analysis both hypergraphs are regarded as families on $U$, with the same notation.

A \emph{prefix} $a=(a_1,\ldots,a_\ell)\in\{0,1\}^{\ell}$, where $0\le\ell\le v$, assigns $x_{u_r}=a_r$ for $r\in[\ell]$. Write $\varepsilon$ for the unique empty prefix.  Its \emph{length} or \emph{depth} is $|a|=\ell$. The empty prefix has depth zero and is also called the \emph{root}. A prefix is \emph{complete} if $\ell=v$. The \emph{parent} of a nonempty prefix deletes its last bit. The prefixes form a rooted binary tree, and a \emph{path} is a sequence starting at the root and moving to a child at each step. If $\ell<v$, the \emph{children} $a0,a1$ append the indicated bit at $u_{\ell+1}$. A set $X\subseteq U$ \emph{extends} $a$ if $u_r\in X$ exactly when $a_r=1$, for all $r\le\ell$.

Given a prefix $a$, define the assigned-one, assigned-zero, and unassigned coordinate sets by
\begin{equation}\label{eq:prefixsets}
 P_1(a)=\{u_r:r\le\ell,\ a_r=1\},\quad
 P_0(a)=\{u_r:r\le\ell,\ a_r=0\},\quad
 Z(a)=U\setminus\{u_1,\ldots,u_\ell\}.
\end{equation}

Variables in $P_1(a)$ and $P_0(a)$ will also be called \emph{prefix ones} and \emph{prefix zeros}, respectively. The three sets are disjoint and partition $U$. Thus $X$ extends $a$ if and only if
\begin{equation}\label{eq:prefix-extension}
 P_1(a)\subseteq X\subseteq P_1(a)\cup Z(a).
\end{equation}
The term \emph{unread} will mean unassigned by the current prefix, namely membership in $Z(a)$.

\begin{definition}[Feasible prefix]\label{def:feasible}
A prefix is \emph{feasible} if some gap extends it. It is \emph{infeasible} if no gap extends it.
\end{definition}
A complete feasible prefix is itself a gap: its support is its only extending assignment. Feasibility is a property for the proof; the algorithm below does not query it.

A \emph{partial assignment}, also called a \emph{partial predictor} when used in the prediction rules, is a function $\rho:D\to\{0,1\}$ with $D\subseteq U$. Its domain $\dom(\rho)=D$ consists of the variables on which it specifies bits; it leaves $U\setminus D$ unspecified. It \emph{agrees with}, or is \emph{consistent with}, a prefix $a$ if
\begin{equation}\label{eq:agreement}
 \rho(u_r)=a_r\qquad(r\le\ell,\ u_r\in\dom(\rho)).
\end{equation}
It agrees with the full assignment
represented by $X\subseteq U$  if $\rho(u)=\one_X(u)$ for every \(u\in\operatorname{dom}(\rho)\). The domain is fixed independently of the current prefix: a predictor may specify a bit at a currently unread variable. Two partial assignments $\rho,\sigma$ \emph{conflict at $u$} if $u\in\dom(\rho)\cap\dom(\sigma)$ and $\rho(u)\ne\sigma(u)$. A collection $\CC$ of partial predictors \emph{covers} a set
$I\subseteq U$ if every variable in $I$ is specified by at least
one predictor in $\CC$; equivalently,
\[
I\subseteq\bigcup_{\rho\in\CC}\operatorname{dom}(\rho).
\] A collection $\CC$ agrees with a prefix if every predictor in $\CC$ agrees with that prefix.

\section{Objects used by the overall algorithm}\label{subsec:params}
Throughout this section and all nontrivial-case proofs, the preliminary tests are understood to have passed. Thus $\HH,\LL$ are nonempty reduced hypergraphs with nonempty edges,~\eqref{eq:intersection} holds, and $U$ is their active universe. Algorithm~\ref{alg:search} checks these prerequisites before constructing the objects below.

\subsection{Distinct partial predictors and fixed indexing}
A \emph{pivot} is a chosen vertex of an edge. For $E\in\HH$ and pivot $i\in E$, let the partial predictor $p_{E,i}$ have domain $E$ and specify
\[
 p_{E,i}(i)=1,\qquad p_{E,i}(u)=0\quad(u\in E\setminus\{i\}).
\]
For $T\in\LL$ and pivot $j\in T$, let $q_{T,j}$ have domain $T$ and specify
\[
 q_{T,j}(j)=0,\qquad q_{T,j}(u)=1\quad(u\in T\setminus\{j\}).
\]
Both are unspecified off their domains. Let $\EE$ be the set of these partial assignments with duplicates removed: equality means equality of domains and of all specified bits. A \emph{generating triple} records the input family, edge, and pivot, such as $(\HH,E,i)$.

We fix the following indexing so that every enumeration and call record refers to the same predictor identities: put family $\HH$ before $\LL$, order edges by their $v$-bit incidence vectors in the fixed variable order, and order pivots by their variable indices. Order triples lexicographically by these three keys. Retain for each distinct partial assignment its first generating triple, and index $\EE$ by the retained triples. Distinct triples may induce the same assignment, for example $p_{\{u,w\},u}=q_{\{u,w\},w}$ if that edge belongs to both inputs. 

Set
\begin{equation}\label{eq:params1}
 R=|\EE|,\qquad K=R+2,\qquad B=\ceil{\log K}.
\end{equation}
Under our preprocessing assumptions, these parameters satisfy
\[
R\ge2,\qquad K\ge4,\qquad B\ge2.
\]
Indeed, choose $E\in\HH$ and $T\in\LL$. The intersection condition
gives a vertex $i\in E\cap T$. Since
$p_{E,i}(i)=1$ and $q_{T,i}(i)=0$, these are distinct members
of $\EE$, proving $R\ge2$. The remaining inequalities follow
from the parameter definitions.

\begin{lemma}[Size of the predictor universe]\label{lem:predictor-size}
The input after the preprocessing of Section~\ref{subsec:preprocessing} satisfies
\[
 R\le\sum_{E\in\HH}|E|+\sum_{T\in\LL}|T|\le N-2,
 \qquad |\HH|,|\LL|\le R,\qquad v\le2R.
\]
Consequently $K\le N$, $B\le\ceil{\log N}$, and $\log(v+1)=O(B)$.
The edge-size tests also give
$R\le2|\HH||\LL|$ and $B=O(\log\mu)$.
\end{lemma}
\begin{proof}
Before duplicate predictors are removed there is one per edge--pivot incidence, so their number is the incidence sum. The definition~\eqref{eq:size} bounds this sum by $N-2$.

Choose one pivot in each edge of $\HH$. Each resulting predictor has exactly that edge as its domain, so distinct edges yield distinct partial assignments. Each chosen partial assignment belongs to $\EE$:
removing duplicates retains one copy of every distinct
partial assignment, regardless of which generating
triple represents it. This gives $|\HH|\le R$; the identical argument within $\LL$ gives $|\LL|\le R$.
Every active variable $u$ is the unique specified one in $p_{E,u}$ for an edge $E$ containing it, or the unique specified zero in $q_{T,u}$ for an edge $T$ containing it. Count the pairs $(\rho,u)$, with $\rho\in\EE$ and
$u\in\operatorname{dom}(\rho)$, for which $u$ is either the
unique vertex assigned one by $\rho$ or the unique vertex
assigned zero by $\rho$. Each predictor contributes at most
two such pairs, so there are at most $2R$ pairs.

Every $u\in U$ appears in at least one pair. Indeed, if
$u\in E$ for some $E\in\HH$, then $p_{E,u}$ assigns one
uniquely at $u$. Otherwise, since $u$ is active, it belongs
to some $T\in\LL$, and $q_{T,u}$ assigns zero uniquely at $u$.
Removing duplicate predictors preserves these properties
of the resulting partial assignment. Thus the number of
distinct vertices is at most the number of counted pairs,
and hence $v=|U|\le 2R$. 

Finally $K=R+2\le N$ and $v+1\le2R+1<2K\le2^{B+1}$ prove the logarithmic bounds.
Equation~\eqref{eq:bounded-incidences} bounds $R$
by $2|\HH||\LL|$. Since
$2|\HH||\LL|+2\le\mu^2$, this also proves
$B\le\ceil{2\log\mu}=O(\log\mu)$.
\end{proof}

\subsection{Parameters and counter}
Define once, after preprocessing,
\begin{equation}\label{eq:params2}
 t=\ceil{\sqrt B},\qquad S=\ceil{8B/t}+2.
\end{equation}
Thus $t$ is the least positive integer with $t^2\ge B$.
It limits the number of selected edges in a completion
test; $S$ limits the size of each predictor collection
enumerated by Algorithm~\ref{alg:search}. The counter $M$,
initially zero, counts departures. An invoked recursive
call must satisfy the budget
\begin{equation}\label{eq:budgets}
 0\le M\le8B.
\end{equation}
Both parameters are positive integers for every $B\ge2$.

\subsection{Candidate assignments and completion tests}\label{subsec:candidates}

For any family $\mathcal F$ of subsets of $U$, write
\[
\bigcup\mathcal F
:=\bigcup_{E\in\mathcal F}E
=\{u\in U:\exists E\in\mathcal F,\ u\in E\},
\qquad
\bigcup\varnothing:=\varnothing.
\]
A \emph{completion} of a prefix is a full assignment extending that prefix. A \emph{candidate} is a full assignment that will be checked for the gap property~\eqref{eq:gap}; the name asserts no correctness before this check. For a prefix $a$ and a chosen subfamily $\mathcal A\subseteq\HH$ with $|\mathcal A|\le t$, define its \emph{upper candidate}
\begin{equation}\label{eq:upper}
 X^+(a,\mathcal A)=P_1(a)\cup\left(Z(a)\setminus\bigcup_{E\in\mathcal A}E\right).
\end{equation}
For $\mathcal B\subseteq\LL$ with $|\mathcal B|\le t$, define its \emph{lower candidate}
\begin{equation}\label{eq:lower}
 X^-(a,\mathcal B)=P_1(a)\cup\left(Z(a)\cap\bigcup_{T\in\mathcal B}T\right).
\end{equation}
The \emph{selected edges} are exactly the members of the current $\mathcal A$ or $\mathcal B$. The union of an empty selected family is $\varnothing$.
Both candidates extend $a$, since the second part of each formula is contained in $Z(a)$ and the first part is exactly $P_1(a)$. Neither candidate is guaranteed to be a gap.

The completion test $\Complete(a)$ checks all these candidates, returning a verified gap or \textnormal{\textsc{fail}}. Its implementation follows the overall algorithm. A successful completion test is a call returning a gap, and its completion type is $+$ or $-$ according to the formula used. Failure does not prove infeasibility.

\subsection{Residual hypergraphs and recursive state}\label{subsec:residual}
For a prefix $a$ define the reduced residual pair on $Z(a)$ by
\begin{equation}\label{eq:residual}
 \HH_a=\Min\{E\cap Z(a):E\in\HH,\ E\cap P_1(a)=\varnothing\},\quad
 \LL_a=\Min\{T\cap Z(a):T\in\LL,\ T\cap P_0(a)=\varnothing\}.
\end{equation}
The residual pair records the edges still to be met or avoided by an extension of the prefix; its exact gap-extension property is proved in Lemma~\ref{lem:residual}. The next variable is always $u_{|a|+1}$ in the fixed order. All numerical parameters and original predictor identities are fixed once at the outer root; residual reduction neither restarts prediction weights nor recomputes the parameters. The original $\HH,\LL$ remain globally available: completion candidates and predictors always use original edges.

A recursive call has arguments $(\HH_a,\LL_a,a,\Sigma,\CC)$.
Here $\CC\subseteq\EE$, $|\CC|\le S$, is fixed for the
entire recursive search started for that collection.
The prediction state $\Sigma$ and its initial value
$\Sigma_0$ are defined in~\eqref{eq:state-vector}--
\eqref{eq:initial-state}. Appending one assigned bit updates
that state by Algorithm~\ref{alg:update}; these updates use
the same voting rule at every depth, without reinitialization.
The return symbol \textnormal{\textsc{not\_found}} means
only that this search with its particular collection and
departure budget found no witness. It does not assert that
the residual pair is dual. Only Algorithm~\ref{alg:search}
returns \textnormal{\textsc{dual}}, after all collections
have been tried. For a fixed collection, $\Explore$ follows
at most one recursive child at each depth and returns a
verified gap or \textnormal{\textsc{not\_found}}.

\section{Overall recursive algorithm}\label{sec:algorithm}\label{subsec:search}
\begin{theorem}[One-phase bound]\label{thm:one-phase}
For two reduced input hypergraphs $\HH,\LL$ on $U_0$,
duality can be tested deterministically in
$2^{O(\Phi(\mu))}(n+1)^{O(1)}$ bit operations, and hence
in $2^{O(\Phi(N))}=N^{O(\sqrt{\log N})}$ bit operations.
Every nondual input yields a support for which the two
conditions in~\eqref{eq:witness} differ.
\end{theorem}

All edge and predictor enumerations use their fixed orders.
Subfamilies and predictor collections are enumerated first
by cardinality, then lexicographically by their increasing
lists of fixed indices.
Returned supports on $U$ are restored to the original vertex
names and extended by zero outside $U$. The failure symbol
$\textnormal{\textsc{not\_found}}$ concerns a search with a
particular collection and does not assert duality.
\begin{procedure}{Monotone duality test $\Search(\HH,\LL)$}
\label{alg:search}
\begin{algorithmic}[1]
\Require The explicit input pair on $U_0$.
\Ensure A nonduality assignment, or $\textnormal{\textsc{dual}}$.
\State Perform all preprocessing in Section~\ref{subsec:preprocessing}.\label{line:preprocess}
\State \textbf{if} preprocessing decides the input \textbf{then} \Return its answer.
\State Form $U,\EE,B,t,S$ using~\eqref{eq:params1}--\eqref{eq:params2}.\label{line:parameters}
\ForAll{$\CC\subseteq\EE$ with $|\CC|\le S$, in the fixed order}\label{line:collections}
 \State Initialize $\Sigma_0$ by~\eqref{eq:initial-state}.\label{line:initialize}
 \State $x\gets\Explore(\HH,\LL,\varepsilon,\Sigma_0,\CC)$.\label{line:outer-call}
 \State \textbf{if} $x\ne\textnormal{\textsc{not\_found}}$ \textbf{then} \Return $x$.
\EndFor
\State \Return $\textnormal{\textsc{dual}}$.
\end{algorithmic}
\end{procedure}
\section{Subroutines and prediction rules}\label{sec:subroutines}

\subsection{The completion subroutine}\label{subsec:complete}
Write $\HH=\{E_1,\ldots,E_{m_H}\}$ and $\LL=\{T_1,\ldots,T_{m_L}\}$ using their fixed edge indexing. An increasing tuple $i_1<\cdots<i_j$ selects each $j$-edge subfamily exactly once. For $j=0$, there is one empty tuple and its selected family is empty.

\begin{procedure}{Extremal-completion test $\Complete(a)$}
\label{alg:complete}
\begin{algorithmic}[1]
\Require A prefix $a$ with $0\le |a|\le v$.
\Ensure A gap extending $a$, or \textnormal{\textsc{fail}}.
\For{$j=0,\ldots,\min\{t,|\HH|\}$}
  \ForAll{$1\le i_1<\cdots<i_j\le |\HH|$}\label{line:upper-selection}
    \State $\mathcal A\gets\{E_{i_1},\ldots,E_{i_j}\}$;
      $X\gets X^+(a,\mathcal A)$.\label{line:upper-candidate}
    \State \textbf{if} $X$ satisfies~\eqref{eq:gap} \textbf{then} \Return $X$.\label{line:upper-check}
  \EndFor
\EndFor
\For{$j=0,\ldots,\min\{t,|\LL|\}$}
  \ForAll{$1\le i_1<\cdots<i_j\le |\LL|$}\label{line:lower-selection}
    \State $\mathcal B\gets\{T_{i_1},\ldots,T_{i_j}\}$;
      $X\gets X^-(a,\mathcal B)$.\label{line:lower-candidate}
    \State \textbf{if} $X$ satisfies~\eqref{eq:gap} \textbf{then} \Return $X$.\label{line:lower-check}
  \EndFor
\EndFor
\State \Return \textnormal{\textsc{fail}}.
\end{algorithmic}
\end{procedure}

 If $a$ is complete, then $Z(a)=\varnothing$, and every candidate is $P_1(a)$. Consequently, if $a$ is also feasible, it is itself a gap and this call succeeds. This fact is used at the endpoint of the canonical path in Lemma~\ref{thm:search-correct}.

Every enumerated candidate is checked, including the selected families used in Lemma~\ref{lem:grouping}.

\begin{remark}[The empty-prefix completion test]\label{rem:empty-completion}
After preprocessing, $\Complete(\varepsilon)$ always fails,
so Algorithm~\ref{alg:search} omits this call.
For a nonempty selected family $\mathcal A\subseteq\HH$,
the upper candidate $U\setminus\bigcup\mathcal A$ misses
each selected edge. For $\mathcal A=\varnothing$, the
candidate is $U$, which contains an edge of the nonempty
family $\LL$. Similarly, a lower candidate from a nonempty
$\mathcal B\subseteq\LL$ contains a selected edge, whereas
the candidate for $\mathcal B=\varnothing$ is empty and
misses an edge of the nonempty family $\HH$.
Thus none of these candidates is a gap.
\end{remark}

\subsection{Prediction terminology and update rules}\label{subsec:prediction}
A \emph{step}, also called a \emph{round}, processes the next variable in the fixed order. 
At each step, let $u$ be the next unassigned variable.
Before choosing its assigned value $b\in\{0,1\}$,
a deterministic \emph{preference rule} chooses  a preferred value
$\delta\in\{0,1\}$ from the current prediction state which is defined only by the input, previous bits, and next variable.  A \emph{departure} is a step with $b\ne\delta$; its \emph{sign} is the assigned value $b$. A \emph{departure assigning one} has $b=1$ and $\delta=0$; a \emph{departure assigning zero} has $b=0$ and $\delta=1$. A step with $b=\delta$ is a \emph{nondeparture}. These notions apply to all observed sequences, irrespective of feasibility.

A \emph{weighted pool} is an indexed finite family of
predictors with nonnegative rational weights. We use one
such pool, with every initial weight equal to one. Each
partial assignment in $\EE$ occurs exactly once; different
generating triples for the same assignment create no
additional copies. Predictor domains, specified values,
and vote fractions remain fixed throughout the algorithm.
Only the weights change. A zero-weight predictor remains
in the pool with zero contribution.

\paragraph{Voting pool.}
For each partial predictor $\rho\in\EE$ and current variable $u$, define its vote fractions
\[
 \pi_{\rho,u}(b)=
 \begin{cases}
 1,&u\in\dom(\rho),\ \rho(u)=b,\\
 0,&u\in\dom(\rho),\ \rho(u)\ne b,\\
 1/2,&u\notin\dom(\rho).
 \end{cases}
\]
Add two auxiliary \emph{biased predictors} $e_+$ and $e_-$.
For every variable $u$, their vote fractions $\pi_{e_+,u}(b)$, $\pi_{e_-,u}(b)$ are defined as follows:
\[
\begin{array}{c|cc}
 & b=0 & b=1\\ \hline
e_+ & 1/4 & 3/4\\
e_- & 3/4 & 1/4
\end{array}
\]
Thus $e_+$ always favors value one, whereas $e_-$ always
favors value zero. These are deterministic fractional
votes; no value is chosen randomly from these fractions.
Unlike the partial predictors in $\EE$, these auxiliary
predictors specify vote fractions directly rather than
arising from edge--pivot assignments. Let
\(
\mathcal V:=\EE\mathbin{\dot\cup}\{e_+,e_-\}
\), where $\dot\cup$ indicates that the two auxiliary predictors are additional, distinct members. These $K=R+2$ predictors form the voting pool. For each $e\in\mathcal V$, let $\omega_e\ge0$ denote its
current weight, initialized to $\omega_e=1$. Define the total weighted vote for assigning value
$b\in\{0,1\}$ to the next variable $u$, and consequently its preferred value, by
\begin{equation}\label{eq:voting}
 V_b=\sum_{e\in\mathcal V}\omega_e\pi_{e,u}(b),\qquad
 \delta=\begin{cases}1,&V_1\ge V_0,\\0,&V_1<V_0.\end{cases}
\end{equation}

After assigning value $b$ to the next variable $u$, update
the voting weights by
\begin{equation}\label{eq:voting-update}
 \omega'_e=
 \begin{cases}
 2\pi_{e,u}(b)\omega_e,&b\ne\delta,\\
 \omega_e,&b=\delta,
 \end{cases}
 \qquad(e\in\mathcal V).
\end{equation}
For a partial predictor, a departure therefore doubles its
weight if it specifies $b$, sets its weight to zero if it
specifies $1-b$, and leaves its weight unchanged if it
does not specify $u$. The two biased predictors always
retain positive weights. Increment $M$ on a departure and
leave it unchanged otherwise. Appendix~\ref{app:weight-example}
illustrates, with an example, the votes and updates at prefixes of lengths
zero, one, and two.

\subsection{Prediction state and the comparison path}\label{subsec:state}
The prediction state is the vector
\begin{equation}\label{eq:state-vector}
 \Sigma=(\boldsymbol\omega,M),\qquad
 \boldsymbol\omega=(\omega_e)_{e\in\mathcal V}.
\end{equation}
Its initial value is
\begin{equation}\label{eq:initial-state}
 \Sigma_0=(\mathbf1_K,0),
\end{equation}
where $\mathbf1_K$ is the length-$K$ all-one vector.
The collection $\CC$ is a fixed argument of a search and is
not part of $\Sigma$. Processing an assigned prefix with
the voting and update rules determines its state uniquely,
independently of the collection.

For analysis, assume that a gap exists and imagine choosing
each next bit so that a gap extension remains whenever
possible. More precisely, the \emph{canonical feasible
path} starts at $\varepsilon$ with $\Sigma_0$.
At an incomplete feasible prefix $a$, compute $\delta$ by~\eqref{eq:voting}.
If $a\delta$ is feasible, take that child; otherwise take
$a(1-\delta)$. Process the chosen bit with~\eqref{eq:voting-update}
and increment $M$ if it is a departure. At least one child
of a feasible incomplete prefix is feasible, so this defines
a feasible prefix at every depth through $v$. Collection
restrictions and budget tests are not used to define this
path. Every departure on it is a \emph{forced decision}:
the preferred child has no gap extension. A forced decision
assigning one is called a \emph{forced one}, and one assigning
zero a \emph{forced zero}. Departures on arbitrary search
paths need not be forced.

\begin{center}
\begin{tabular}{ll}
\toprule
Term & Defining condition at the current step\\
\midrule
Preference & $\delta$ from~\eqref{eq:voting}\\
Departure / nondeparture & $b\ne\delta$ / $b=\delta$\\
Within budget & $M\le8B$\\
Forced decision & A departure on the canonical feasible path\\
\bottomrule
\end{tabular}
\end{center}

\subsection{The recursive subroutine}\label{subsec:explore}
For $u$ the next unassigned variable, the two residual children can be formed directly from the current pair:
\begin{align}
 \HH_{a0}&=\Min\{E\setminus\{u\}:E\in\HH_a\},&
 \LL_{a0}&=\Min\{T\in\LL_a:u\notin T\},\label{eq:child0}\\
 \HH_{a1}&=\Min\{E\in\HH_a:u\notin E\},&
 \LL_{a1}&=\Min\{T\setminus\{u\}:T\in\LL_a\}.\label{eq:child1}
\end{align}

A child state is within budget precisely when its departure
counter satisfies~\eqref{eq:budgets}. The preference below
is computed from the parent state before the next bit is
assigned.

\begin{procedure}{Recursive search $\Explore(\HH_a,\LL_a,a,\Sigma,\CC)$}
\label{alg:explore}
\begin{algorithmic}[1]
\Require Residuals are~\eqref{eq:residual}; $\Sigma$ is the state after $a$;
 $a$ agrees with $\CC$; $M$ satisfies~\eqref{eq:budgets}.
\Ensure A checked original gap or $\textnormal{\textsc{not\_found}}$.
\State \textbf{if} $\varnothing\in\HH_a$ or $\varnothing\in\LL_a$ \textbf{then} \Return $\textnormal{\textsc{not\_found}}$.\label{line:empty-stop}
\If{$|a|=v$}\label{line:full-prefix}
 \State \textbf{if} $P_1(a)$ satisfies~\eqref{eq:gap} \textbf{then} \Return $P_1(a)$.
 \State \Return $\textnormal{\textsc{not\_found}}$.
\EndIf
\For{$b=0,1$, in this order}\label{line:child-tests}
 \State $x\gets\Complete(ab)$.
 \State \textbf{if} $x\ne\textnormal{\textsc{fail}}$ \textbf{then} \Return $x$.
\EndFor
\State $u\gets u_{|a|+1}$; compute $\delta$ by~\eqref{eq:voting}.\label{line:prediction}
\State $B_{\CC}(u)\gets\{\rho(u):\rho\in\CC,\ u\in\dom(\rho)\}$.\label{line:specifications}
\State \textbf{if} $B_{\CC}(u)=\{0,1\}$ \textbf{then} \Return $\textnormal{\textsc{not\_found}}$.\label{line:conflict}
\State $b\gets$ the unique element of $B_{\CC}(u)$ if it is nonempty, and $b\gets\delta$ otherwise.\label{line:consistency-filter}
\State $\Sigma'\gets\Call{Update}{\Sigma,u,b,\delta}$.\label{line:state-update}
\If{the counter $M'$ in $\Sigma'$ satisfies $M'\le8B$}\label{line:budget-filter}
 \State Form $(\HH_{ab},\LL_{ab})$ by~\eqref{eq:child0}--\eqref{eq:child1}.\label{line:child-pair}
 \State \Return $\Explore(\HH_{ab},\LL_{ab},ab,\Sigma',\CC)$.\label{line:recursive-call}
\EndIf
\State \Return $\textnormal{\textsc{not\_found}}$.
\end{algorithmic}
\end{procedure}

\begin{procedure}{Prediction-state update $\textnormal{\textsc{Update}}(\Sigma,u,b,\delta)$}
\label{alg:update}
\begin{algorithmic}[1]
\Require The parent state, next variable $u$, assigned bit $b$, and preference $\delta$ computed from that state.
\Ensure The state obtained by appending $b$, without modifying the parent.
\State $\Sigma'\gets\Sigma$; use primes for the copied components.\label{line:update-copy}
\If{$b\ne\delta$}
 \State $\omega'_e\gets2\pi_{e,u}(b)\omega_e$ for every $e\in\mathcal V$.\label{line:update-voting}
 \State $M'\gets M+1$.
\EndIf
\State \Return $\Sigma'$.
\end{algorithmic}
\end{procedure}
All components not explicitly changed retain their copied
values. Both child completion tests precede the conflict
test, the choice of the recursive bit, and the departure-budget
test. Lemma~\ref{thm:search-correct} explains why this order
is needed. Note that the voting update applies to every
predictor in $\mathcal V$, including those outside $\CC$.
The collection determines the recursive bit; it does not
restrict which predictors are updated.

\section{Feasible paths, private edges, and grouping}\label{sec:structural}

\subsection{Analysis overview and private-edge terminology}\label{sec:overview}
For a fixed gap $X$, an edge $E\in\HH$ is \emph{private
for a one at $i$ relative to $X$} if $E\cap X=\{i\}$.
An edge $T\in\LL$ is \emph{private for a zero at $j$
relative to $X$} if $T\setminus X=\{j\}$. The arguments below
obtain these edges for forced decisions and prove
the grouping lemma. The multiplicative update keeps total
voting weight at most $K$; hence a consistent partial
predictor can specify at most $B$ departure coordinates.
Opposing private edges and the two biased predictors then
bound all canonical departures by $8B$. At a failed canonical
prefix, grouping these departures gives a collection of
size at most $S$. The remaining proofs show that its unique
recursive path reaches the required prefix, that call
records have length $O(B+B^2/t)$, and that child completion
tests find a gap whenever one exists. Combining the number
of collections with the $2^{O(Bt)}N^{O(1)}$ completion cost
gives the running-time bound.

\subsection{Residual invariants and private edges}

The canonical feasible path and forced decisions were defined in
Section~\ref{subsec:state}, and private edges relative
to a gap in Subsection~\ref{sec:overview}. This section proves the structural properties used there. Fix the preprocessed input satisfying the nonempty-edge and intersection prerequisites from Sections~\ref{subsec:preprocessing} and~\ref{subsec:params}. In particular, all later references to feasibility refer to gaps of this fixed pair.

\begin{lemma}[Residual and state invariants]\label{lem:residual}
Every invocation of $\Explore$ satisfies all four
conditions in its input specification: its residual
families are given by~\eqref{eq:residual}, its state
is obtained by processing its prefix, its prefix
agrees with $\CC$, and its departure counter $M$ satisfies
the budget~\eqref{eq:budgets}. For every prefix $a$ and $Y\subseteq Z(a)$, $P_1(a)\cup Y$ is a gap precisely when $Y$ meets every member of $\HH_a$ and contains no member of $\LL_a$. An empty edge in either residual family therefore excludes a gap extension.
\end{lemma}
\begin{proof}
We verify the extension property, the child formulas, and
then the four call invariants.

\paragraph{Gap extensions.}
Let $X=P_1(a)\cup Y$ with $Y\subseteq Z(a)$. An original
edge $E\in\HH$ meeting $P_1(a)$ is already met by $X$;
otherwise
\[
 E\cap X=(E\cap Z(a))\cap Y.
\]
An original edge $T\in\LL$ meeting $P_0(a)$ cannot be
contained in $X$; otherwise
\[
 T\subseteq X\quad\Longleftrightarrow\quad T\cap Z(a)\subseteq Y.
\]
In either residual family, every edge contains an
inclusion-minimal edge. Consequently, meeting every edge
is equivalent to meeting every minimal edge, and containing
no edge is equivalent to containing no minimal edge.
These observations prove the asserted gap-extension
equivalence after the reductions in~\eqref{eq:residual}.
If $\varnothing\in\HH_a$, no $Y$ meets that edge; if
$\varnothing\in\LL_a$, every $Y$ contains that edge.
Either case excludes a gap extension and justifies
line~\ref{line:empty-stop}.

\paragraph{Child residuals.}
For $u=u_{|a|+1}$, both children have unread set
$Z(a)\setminus\{u\}$. Appending zero leaves $P_1(a)$
unchanged and adds $u$ to $P_0(a)$; appending one leaves
$P_0(a)$ unchanged and adds $u$ to $P_1(a)$. Substitution
in~\eqref{eq:residual}, before reduction, gives exactly
the two operations in~\eqref{eq:child0}--\eqref{eq:child1}:
delete $u$ from every edge, or retain only edges avoiding $u$.

These operations may be applied to an already reduced
parent. Indeed, every parent edge $F$ contains a minimal
parent edge $F_0\subseteq F$. Under deletion,
$F_0\setminus\{u\}\subseteq F\setminus\{u\}$; under
retention, $u\notin F$ implies $u\notin F_0$. Thus every
edge produced from the unreduced parent contains an edge
produced from the reduced parent. Conversely, the latter
edges also occur among the former. Their inclusion-minimal
members therefore coincide, proving the child formulas.

\paragraph{Call invariants.}
Induct on the invoked prefix length. At the root the
residuals are the original reduced families, the state is
$\Sigma_0$, every collection agrees with the empty prefix,
and $M=0$. Suppose the four conditions hold at a call with
prefix $a$ that invokes a child $ab$. The child formulas
just proved give precisely its residual families.
Algorithm~\ref{alg:update} processes the appended bit from
a copy of the parent state, giving the state after $ab$.
Every predictor in $\CC$ already agrees with $a$.
Line~\ref{line:conflict} of Algorithm~\ref{alg:explore}
excludes conflicting specifications at the next variable.
Line~\ref{line:consistency-filter} then chooses the
collection's specified bit, if any. Thus $\CC$ agrees with
$ab$. Finally, line~\ref{line:budget-filter} permits the
invocation only if $M'\le8B$; the update preserves
nonnegativity of this counter. All four conditions hold
at the child, completing the induction.

\end{proof}

\begin{lemma}[Private edges at one common extension]\label{lem:private}
Fix a prefix $a$ of the canonical feasible path and
a gap $X$ extending $a$.
For every departure assigning one at a coordinate
$i\le |a|$ along this path, there exists
$E_i\in\HH$ such that
\begin{equation}\label{eq:privateH}
 E_i\cap X=\{i\}.
\end{equation}
For every departure assigning zero at a coordinate
$j\le |a|$ along this path, there exists
$T_j\in\LL$ such that
\begin{equation}\label{eq:privateL}
 T_j\setminus X=\{j\}.
\end{equation}
The predictors $p_{E_i,i}$ and $q_{T_j,j}$ agree with $X$ wherever specified, and hence with the whole prefix $a$.
\end{lemma}
\begin{proof}
For the proof, let $\delta_r$ denote the preference at coordinate $r$ along the canonical path. For a departure assigning value one at coordinate $i$ (that is, $\delta_i=0$, and $a_i=1$), let $a_{<i}$ denote the path's bits strictly before position $i$ and $x'$ be the full assignment with support
$X\setminus\{i\}$. Since $x'$ agrees with the canonical path
at every coordinate preceding $i$, and has $x'_i=0$,
it extends the rejected child prefix
$a_{<i}0$, which is infeasible. Hence $x'$ cannot be a gap. The bits after position $i$ need not follow the path that would have been predicted from this child; infeasibility excludes every possible continuation. For every $T\in\LL$, $T\nsubseteq X$; therefore $T\nsubseteq X\setminus\{i\}$ as well. Of the two gap conditions, only meeting every $\mathcal H$-edge can fail. Some $E_i\in\HH$ consequently has $E_i\cap(X\setminus\{i\})=\varnothing$. Since $X$ meets $E_i$, identity~\eqref{eq:privateH} follows.

For a departure assigning value zero at $j$ (that is, $\delta_j=1$, and $a_j=0$), the support $X\cup\{j\}$ agrees with the path before $j$ and takes the rejected preferred one at $j$. It extends an infeasible child and is not a gap. It still meets every member of $\HH$, since $X$ did. It therefore contains some $T_j\in\LL$. As $X$ contains none, identity~\eqref{eq:privateL} follows. 

Both arguments keep the same $X$ while choosing the private edges for all earlier departures. On $E_i$, $X$ has value one only at $i$, exactly as $p_{E_i,i}$ specifies. On $T_j$, $X$ has value zero only at $j$, exactly as $q_{T_j,j}$ specifies. Since $X$ extends the current prefix, both partial predictors also agree with that prefix.
\end{proof}

\begin{corollary}[Opposing private edges]
\label{cor:opposing}
Fix a prefix $a$ of the canonical feasible path and
a gap $X$ extending $a$.
Let $i,j\le |a|$ be coordinates of departures along
this path assigning one and zero, respectively.
Choose private edges $E_i\in\HH$ and $T_j\in\LL$
as in Lemma~\ref{lem:private}, relative to this same
gap $X$, so that
\[
E_i\cap X=\{i\},
\qquad
T_j\setminus X=\{j\}.
\]
Then
\begin{equation}\label{eq:opposing}
\varnothing\ne E_i\cap T_j\subseteq\{i,j\}.
\end{equation}
Consequently, $j\in E_i$ or $i\in T_j$.
\end{corollary}

\begin{proof}
The intersection condition~\eqref{eq:intersection}
gives $E_i\cap T_j\ne\varnothing$.

Let $u\in E_i\cap T_j$.
If $u\in X$, then $u\in E_i\cap X=\{i\}$,
so $u=i$.
If $u\notin X$, then
$u\in T_j\setminus X=\{j\}$, so $u=j$.
Thus every element of $E_i\cap T_j$ belongs to
$\{i,j\}$, proving~\eqref{eq:opposing}.

Since the intersection is nonempty, it contains
$i$ or $j$. In the first case $i\in T_j$;
in the second case $j\in E_i$.
\end{proof}
\subsection{Grouping forced decisions at a failed prefix}

\begin{lemma}[Grouping]\label{lem:grouping}
Let $a$ be a prefix of the canonical feasible path for which $\Complete(a)$ fails.
\begin{enumerate}[label=(\roman*)]
\item Let $I\subseteq[|a|]$ be any nonempty set of at most $t$ coordinates of departures assigning one.
There exist $T\in\LL$ and $y\in T\cap Z(a)$ such that $q_{T,y}$ agrees with $a$ and $q_{T,y}(i)=1$ for every $i\in I$.
\item Let $J\subseteq[|a|]$ be any nonempty set of at most $t$ coordinates of departures assigning zero.
There exist $E\in\HH$ and $y\in E\cap Z(a)$ such that $p_{E,y}$ agrees with $a$ and $p_{E,y}(j)=0$ for every $j\in J$.
\end{enumerate}
\end{lemma}
\begin{proof}
Since $a$ is feasible, there is a gap $X$ extending it; fix one such $X$ throughout.

For (i), fix $I$ as in the statement. For each $i\in I$, Lemma~\ref{lem:private} supplies an edge $E_i\in\HH$ with $E_i\cap X=\{i\}$. Set
\[
 \mathcal A=\{E_i:i\in I\},\qquad X^+=X^+(a,\mathcal A).
\]
Since every $i\in I$ is already assigned, $E_i\cap X\cap Z(a)=\varnothing$. Also $X=P_1(a)\cup(X\cap Z(a))$, because $X$ extends $a$. Thus no unread element of $X$ is excluded by the upper-candidate formula, and $X\subseteq X^+$. In particular, $X^+$ meets every edge of $\HH$.

For each $i\in I$, the variable $i$ is fixed to one and hence belongs to $X^+$. Any other assigned variable of $E_i$ has value zero, by $E_i\cap X=\{i\}$, and retains that value in $X^+$. Every unread variable of $E_i$ is excluded from $X^+$ by~\eqref{eq:upper}, because $E_i\in\mathcal A$. Therefore
\begin{equation}\label{eq:private-upper}
 E_i\cap X^+=\{i\}\qquad(i\in I).
\end{equation}
The family $\mathcal A$ has at most $t$ members, so Algorithm~\ref{alg:complete} tests this candidate. Since the test fails and $X^+$ meets $\HH$, there is $T\in\LL$ with $T\subseteq X^+$. For each $i\in I$, condition~\eqref{eq:intersection} and~\eqref{eq:private-upper} imply
\[
 \varnothing\ne E_i\cap T\subseteq E_i\cap X^+=\{i\}.
\]
Hence $I\subseteq T$.

Since $X$ is a gap, $T\nsubseteq X$; choose $y\in T\setminus X$. Then $y\in X^+\setminus X$. Both $X$ and $X^+$ extend $a$, so they agree on all assigned variables, and consequently $y\in Z(a)$. Every assigned variable of $T$ is fixed to one, because $T\subseteq X^+$. The predictor $q_{T,y}$ assigns one at these variables: its sole specified zero is at the unread variable $y$. Thus it agrees with $a$. Since $I\subseteq T$ and $I$ consists of assigned coordinates, $y\notin I$, and $q_{T,y}(i)=1$ for every $i\in I$.

For (ii), fix $J$ as in the statement. Choose $T_j\in\LL$ with $T_j\setminus X=\{j\}$ for each $j\in J$, and set
\[
 \mathcal B=\{T_j:j\in J\},\qquad X^-=X^-(a,\mathcal B).
\]
Each $j$ is already assigned zero. Thus $T_j\cap Z(a)\subseteq X$, and~\eqref{eq:lower} gives $X^-\subseteq X$. If some $T\in\LL$ were contained in $X^-$, it would also be contained in $X$, contradicting that $X$ is a gap. Hence $X^-$ contains no member of $\LL$.

For each $j\in J$, we have $j\notin X^-$. Every other element of $T_j$ lies in $X$: if assigned, it is a prefix one and belongs to $X^-$; if unassigned, it is included by~\eqref{eq:lower}. Therefore
\begin{equation}\label{eq:private-lower}
 T_j\setminus X^-=\{j\}\qquad(j\in J).
\end{equation}
The family $\mathcal B$ has at most $t$ members, so its candidate is tested. Failure, together with the absence of a contained $\LL$-edge, implies that some $E\in\HH$ misses $X^-$. For each $j\in J$, condition~\eqref{eq:intersection} and~\eqref{eq:private-lower} give
\[
 \varnothing\ne E\cap T_j\subseteq T_j\setminus X^-=\{j\}.
\]
Thus $J\subseteq E$.

Choose $y\in E\cap X$, which exists because $X$ meets every $\HH$-edge. Since $E$ misses $X^-$ and $P_1(a)\subseteq X^-$, $y$ cannot be a prefix one; since $y\in X$ and $X$ extends $a$, it cannot be a prefix zero either. Hence $y\in Z(a)$. Every assigned variable of $E$ is a prefix zero, so $p_{E,y}$ agrees with $a$. Finally, $J\subseteq E$ and $y\notin J$ imply $p_{E,y}(j)=0$ for all $j\in J$.
\end{proof}

The lemma applies to any chosen groups of departures at the same failed prefix $a$. The resulting predictors may disagree on unread variables; only agreement with $a$ is asserted.

\begin{remark}[Uses of the intersection condition]
The intersection condition~\eqref{eq:intersection} is used
to reduce the remaining nonduality problem to gap existence,
to choose the vertices used in the edge-size tests of
Section~\ref{subsec:edge-size}, to infer the nonempty intersection in
Corollary~\ref{cor:opposing}, and to force each chosen group
into a single edge in Lemma~\ref{lem:grouping}. Its opposing-edge
consequence is used in Lemma~\ref{lem:voting}. It also gives
$R\ge2$ when the parameters are formed. The private-edge
argument itself only needs a fixed gap and infeasibility of
the rejected child; the residual-gap equivalence does not
need the intersection condition.
\end{remark}
\section{Analysis of the prediction rules}\label{sec:prediction-analysis}

\subsection{The voting bound}

\begin{lemma}\label{lem:voting}
The canonical feasible path has fewer than $8B$ departures
in every prefix. Moreover, every partial predictor
$\rho\in\EE$ agreeing with an arbitrary prefix
\textup{(not necessarily feasible)} specifies values at
at most $B$ departure coordinates of that prefix.
\end{lemma}

\begin{proof}
Fix an arbitrary prefix $a=(a_1,\ldots,a_\ell)$ and
process its bits according to the prediction rules.
At round $r$, the next variable is $u_r$, the preference
$\delta_r$ is computed from the state after processing
$a_1,\ldots,a_{r-1}$, and the assigned value is $a_r$.
Let $\omega_e(r)$ denote predictor $e$'s voting weight after processing this round, with $\omega_e(0)=1$, and define
\[
V(r):=\sum_{e\in\mathcal V}\omega_e(r).
\]
Here $r=0$ denotes initialization, so
$\omega_e(0)=1$ and $V(0)=K$.

The weighted votes before assigning the value at
round $r$ are
\[
V_b(r):=
\sum_{e\in\mathcal V}
\omega_e(r-1)\pi_{e,u_r}(b),
\qquad b\in\{0,1\}.
\]
Since the two vote fractions of each predictor sum
to one,
\[
V_0(r)+V_1(r)=V(r-1).
\]

If the round is a departure, then $a_r\ne\delta_r$,
so the definition of the preference gives
\[
V_{a_r}(r)\le \frac12 V(r-1).
\]
The voting update therefore yields
\[
V(r)
=\sum_{e\in\mathcal V}
  2\pi_{e,u_r}(a_r)\omega_e(r-1)
=2V_{a_r}(r)
\le V(r-1).
\]
On a nondeparture, no voting weight changes, so
$V(r)=V(r-1)$.
Consequently,
\[
0<V(r)\le K
\]
after every round.
Strict positivity holds because the two biased
predictors start with positive weights and have
departure multipliers $1/2$ or $3/2$.
These total-weight bounds apply to every sequence of assigned
values processed under the prediction rules, whether or not its prefixes are feasible. The argument uses only the definition of the preference and the voting-weight updates.

For $0\le r\le\ell$, consider the first $r$ bits of this arbitrary prefix.
Let
\[
D(r):=\{i\in[r]:a_i\ne\delta_i\}
\]
be the departure coordinates of this prefix. We use the identification $u_i\equiv i$ fixed in Section~\ref{subsec:preprocessing}.
Fix a partial predictor $\rho$ agreeing with these $r$ bits,
and set
\[
c:=|\dom(\rho)\cap D(r)|.
\]
Thus $c$ counts the departure coordinates at which
$\rho$ specifies a value.
At each coordinate $i\in D(r)\cap\dom(\rho)$,
agreement with the prefix gives $\rho(i)=a_i$.
Hence $\pi_{\rho,i}(a_i)=1$, and the departure
update doubles $\rho$'s voting weight.
At each departure coordinate $i\in D(r)\setminus\dom(\rho)$,
the predictor leaves the variable unspecified.
Thus $\pi_{\rho,i}(a_i)=1/2$, and
\(
\omega_\rho(i)
=2\pi_{\rho,i}(a_i)\omega_\rho(i-1)
=\omega_\rho(i-1).
\)
Nondepartures also leave its voting weight unchanged.
Thus
\begin{equation}\label{eq:vote-capacity}
\omega_\rho(r)=2^c\le V(r)\le K,
\qquad
c\le\floor{\log K}\le B.
\end{equation}
This proves the predictor bound for arbitrary prefixes, without a feasibility assumption.

Now fix a prefix of length $r$ of the canonical feasible path and apply these bounds to it.
Let $I_1$ and $I_0$ be the sets of departure coordinates
assigning one and zero, respectively, within this
prefix, and set
$D_1=|I_1|$ and $D_0=|I_0|$.
Since the prefix is feasible, fix a gap $X$ extending
it.
For every departure assigning one at $i$, choose
$E_i\in\HH$ with $E_i\cap X=\{i\}$.
For every departure assigning zero at $j$, choose
$T_j\in\LL$ with $T_j\setminus X=\{j\}$.
These choices are supplied by
Lemma~\ref{lem:private}, relative to the same $X$.

For each of the $D_1D_0$ pairs $(i,j)\in I_1\times I_0$,
Corollary~\ref{cor:opposing} gives
\[
j\in E_i \quad\text{or}\quad i\in T_j.
\]
Fix a departure coordinate $i$ assigning one.
Since $E_i\cap X=\{i\}$, the predictor $p_{E_i,i}$
agrees with $X$ on its domain and therefore agrees
with the prefix.
For every departure coordinate $j\in E_i$ assigning
zero, we have $j\ne i$, and hence
$p_{E_i,i}(j)=0$ by definition.
Thus each such $j$ is a departure coordinate in
the domain of this consistent predictor.
By~\eqref{eq:vote-capacity}, there are at most $B$
such coordinates, that is, $|E_i\cap I_0|\le B$.
Likewise, for a fixed $j$, the predictor $q_{T_j,j}$
specifies one at at most $B$ departure coordinates
$i\in T_j$ assigning one, i.e., $|T_j\cap I_1|\le B$.

Counting the pairs covered by these two conditions,
allowing a pair to be counted twice, gives
\begin{equation}\label{eq:ab}
D_1D_0
\le
\sum_{i\in I_1}|E_i\cap I_0|
+\sum_{j\in I_0}|T_j\cap I_1| 
\le BD_1+BD_0
=B(D_1+D_0).
\end{equation}

Set
\[
m:=\min\{D_1,D_0\},
\qquad
h:=\max\{D_1,D_0\}.
\]
If $h=0$, there are no departures.
Otherwise,~\eqref{eq:ab} implies
\[
mh\le B(m+h)\le 2Bh,
\]
and hence $m\le2B$.

Choose the biased predictor favoring the value assigned
on $h$ departures:
If \(D_1\ge D_0\), choose \(e_+\) and
if \(D_0>D_1\), choose \(e_-\).
Its vote fraction on that value
is $3/4$, so each such departure multiplies its weight
by $2(3/4)=3/2$. Its vote fraction on the opposite
value is $1/4$, so each of the other $m$ departures
multiplies its weight by $2(1/4)=1/2$.
Nondepartures leave its weight unchanged.
Starting from weight one, its weight after round $r$
is therefore
\[
(3/2)^h\,2^{-m}\le V(r)\le K.
\]
Taking logarithms gives
\[
h\log(3/2)\le \log K+m\le B+m.
\]
Since $\log(3/2)>1/2$, it follows that
\[
D_1+D_0=h+m
<2B+3m
\le8B.
\]

This departure bound applies to every prefix of the canonical feasible path, at every depth through $v$.
\end{proof}

\section{Covering a failed prefix and reaching it}\label{sec:encoding}
\begin{lemma}[A collection describing a failed prefix]\label{lem:cover}
Let $a$ be a prefix of the canonical feasible path with
$\Complete(a)$ failing. Then $|a|\le v-1$. There is a
collection $\CC\subseteq\EE$, $|\CC|\le S$, agreeing with
$a$ and specifying its assigned value at every departure
coordinate within $a$.
\end{lemma}
\begin{proof}
A complete feasible prefix has $Z(a)=\varnothing$ and its
only extension $P_1(a)$ is a gap. Both completion formulas
then equal that gap, so failure implies $|a|<v$.

For $b\in\{0,1\}$, let $I_b$ be the set of departure
coordinates within $a$ assigned value $b$.
Lemma~\ref{lem:voting} gives $|I_1|+|I_0|<8B$.
Partition each nonempty $I_b$ into
$\lceil|I_b|/t\rceil$ nonempty groups of size at most $t$.
Any such partition suffices; the coordinate order is
irrelevant. An empty $I_b$ contributes no group.
Apply Lemma~\ref{lem:grouping} at this same prefix $a$
to each group, and let $\CC$ be the set of predictors so
obtained, with duplicates removed. Every member agrees
with the entire prefix $a$, and each departure coordinate
is specified with its assigned value by its group's
predictor. Removing duplicates preserves both properties.
Finally,
\[
 |\CC|\le\ceil{|I_1|/t}+\ceil{|I_0|/t}
 \le (|I_1|+|I_0|)/t+2
 \le\ceil{8B/t}+2=S.
\]
If there are no departures, take $\CC=\varnothing$.
\end{proof}
Note that this collection is one of those enumerated on
line~\ref{line:collections} of Algorithm~\ref{alg:search}.

\begin{lemma}[Reachability]\label{lem:reachability}
Let $a$ and $\CC$ satisfy Lemma~\ref{lem:cover}. The search
for this collection invokes the call with prefix $a$, unless
the overall algorithm returns a gap earlier.
\end{lemma}
\begin{proof}
We prove by induction on $r\in\{0,\ldots,|a|\}$ that
the call with the first $r$ bits of $a$ is invoked unless
a gap has already been returned. If Algorithm~\ref{alg:search}
has not returned earlier, its collection loop reaches
$\CC$ and invokes the empty prefix on
line~\ref{line:outer-call}, proving the base case.

Suppose the call with prefix $p=(a_1,\ldots,a_r)$ is
invoked, where $r<|a|$. By Lemma~\ref{lem:residual}, its
residuals and state are those of the canonical prefix $p$.
Feasibility of $p$ excludes an empty residual edge, so
line~\ref{line:empty-stop} of Algorithm~\ref{alg:explore}
does not return. Also $r<v$, so
line~\ref{line:full-prefix} does not apply. If a completion
test in the loop on line~\ref{line:child-tests} succeeds,
a verified gap is returned and the assertion follows.
Assume both tests fail. Put $u=u_{r+1}$ and $b=a_{r+1}$.

Every member of $\CC$ agrees with $a$, so
$B_{\CC}(u)\subseteq\{b\}$; hence the conflict test on
line~\ref{line:conflict} does not return. If this is a
departure on the canonical path, the covering property
in Lemma~\ref{lem:cover} also gives $b\in B_{\CC}(u)$.
Thus $B_{\CC}(u)=\{b\}$ and
line~\ref{line:consistency-filter} chooses $b$.
If it is a nondeparture, then $b=\delta$; that line
again chooses $b$, either from the collection or as the
default preference.

Algorithm~\ref{alg:update} consequently produces the
canonical state at $pb$. Lemma~\ref{lem:voting} gives
$M'<8B$ there, so line~\ref{line:budget-filter} permits
the recursive invocation on line~\ref{line:recursive-call}.
This proves the induction step. At $r=|a|$ it gives the
required invocation.
\end{proof}

\section{Records and the number of recursive calls}\label{sec:records}
An \emph{invoked call} is an actual invocation of $\Explore$,
including one that stops at an empty residual edge or at
another return instruction without invoking a child.
Its \emph{call record} is
\begin{equation}\label{eq:call-record}
 \mathcal D=(\ell,\CC),\qquad
 0\le\ell\le v,\quad \CC\subseteq\EE,\quad |\CC|\le S,
\end{equation}
where $\ell$ is its prefix length and $\CC$ is the collection
chosen by Algorithm~\ref{alg:search} for that search.

\begin{lemma}[Deterministic reconstruction]\label{lem:record}
The record of an invoked call determines its entire prefix,
residual pair, and state uniquely. They can be reconstructed
by processing at most $v$ assigned bits, with polynomial
work in $N$ per bit.
\end{lemma}
\begin{proof}
We prove by induction on $r\in\{0,\ldots,\ell\}$ that the
first $r$ assigned bits and the corresponding residuals
and state are uniquely determined by $(\ell,\CC)$.
At $r=0$ they are $\varepsilon$, $(\HH,\LL)$, and
$\Sigma_0$.

Suppose they are determined through $r<\ell$. Compute
the preference $\delta$ and $B_{\CC}(u_{r+1})$ from this
state and collection. Since an actual child was invoked,
the conflict test did not return. Its assigned bit is
therefore the unique element of $B_{\CC}(u_{r+1})$ when
nonempty, and $\delta$ otherwise, by
line~\ref{line:consistency-filter} of
Algorithm~\ref{alg:explore}. This determines the next bit.
Applying the formulas of Algorithm~\ref{alg:update} and
\eqref{eq:child0}--\eqref{eq:child1} determines the next
state and residuals uniquely, proving the induction step.

Here reconstruction means recovering these bits, residuals,
and state from the record. It need not enumerate completion
candidates: on an actual history every ancestor completion
test failed, since otherwise the next child would not have
been invoked. An empty residual edge is allowed at the
final reconstructed prefix, because an invocation can
return at that edge. There are at most $\ell\le v$ steps,
each of polynomial bit complexity by
Lemma~\ref{lem:transition-time}. Neither feasibility nor
canonicality is needed.
\end{proof}

\begin{lemma}[Call count and description length]\label{lem:call-count}
All invoked calls, over the collections enumerated by
Algorithm~\ref{alg:search}, have distinct records. Each
record has $O(B+B^2/t)$ bits, and the total number of
invoked calls is $2^{O(B+B^2/t)}$. For
$t=\lceil\sqrt B\rceil$, both bounds become respectively
$O(B^{3/2})$ and $2^{O(B^{3/2})}$.
\end{lemma}
\begin{proof}
Encode $\ell$ in $\lceil\log(v+1)\rceil$ bits. Encode
$|\CC|$ in $\lceil\log(S+1)\rceil$ bits, followed by
the increasing list of its predictor indices in $B$ bits
per index. This width suffices because $R<K\le2^B$.
The fixed-width length field specifies exactly how many
indices follow, so the encoding can be read unambiguously.
Its maximum length is
\begin{equation}\label{eq:record-length}
 L_{\max}=\ceil{\log(v+1)}+\ceil{\log(S+1)}+SB.
\end{equation}
Since $S\le8B/t+3$, $1\le t\le B$, and
$\log(v+1)=O(B)$ by Lemma~\ref{lem:predictor-size},
\begin{equation}\label{eq:record-cost}
 L_{\max}=O(B+B^2/t).
\end{equation}

For a fixed collection, each call invokes at most one
recursive child and its depth increases by one. Thus
there is at most one invocation at each depth. Each
collection is enumerated once, so identical records
represent the same invocation. There are fewer than
$2^{L_{\max}+1}$ binary strings of length at most
$L_{\max}$, proving the call count. Equivalently, it
is bounded directly by
\[
 (v+1)\sum_{s=0}^{\min\{S,R\}}\binom Rs
 \le(v+1)(S+1)R^S=2^{O(B+B^2/t)}.
\]
Finally $t\ge\sqrt B$ gives $B^2/t\le B^{3/2}$,
proving both stated specializations.
\end{proof}

\section{Correctness}\label{sec:correctness}
\begin{lemma}[Correctness of the deterministic search]\label{thm:search-correct}
Algorithm~\ref{alg:search} terminates and returns
$\textnormal{\textsc{dual}}$ exactly on dual inputs. On
every other input it returns a distinguishing assignment.
\end{lemma}
\begin{proof}
Preprocessing terminates and is correct by the arguments of
Section~\ref{subsec:preprocessing}. Every subsequent enumeration
is finite. Each recursive child increases the depth, at most
$v$, and each call has at most one recursive child. This proves
termination, including calls on dual inputs.

After preprocessing, every returned candidate is checked against the original gap
conditions. Restoring the original vertex names and assigning
zero outside $U$ preserves both conditions in~\eqref{eq:witness}. Thus every returned
support is a genuine nonduality witness. A dual input cannot
cause a witness return, so termination makes its answer
$\textnormal{\textsc{dual}}$.

Suppose preprocessing passes on a nondual input. The
intersection test reduces nonduality to the existence of a
gap. Let $a^{(r)}$ be the canonical feasible prefix of depth
$r$. At $r=v$ the completion succeeds, because the complete
prefix is a gap. By Remark~\ref{rem:empty-completion}, the
root completion fails. There is therefore a smallest
$r_*\in\{1,\ldots,v\}$ at which $\Complete(a^{(r_*)})$
succeeds. Set $a=a^{(r_*-1)}$ and write
$a^{(r_*)}=ab$. Then $\Complete(a)$ fails, including when
$a=\varepsilon$.

Lemma~\ref{lem:cover} supplies a collection $\CC$ for this
failed parent, and Lemma~\ref{lem:reachability} reaches its
call unless a gap is found earlier. In that call the empty-edge
test does not return, because $a$ is feasible, and the
full-prefix test does not apply, because $|a|<v$. The loop
on line~\ref{line:child-tests} tests both child completions.
If the earlier one succeeds the algorithm has found a gap;
otherwise it tests $\Complete(ab)$ and finds the gap just
specified.

In particular, the successful child's bit $b$ need not agree
with $\CC$, or obey a departure budget after it is appended.
The collection was constructed to describe only the parent
$a$. Its predictors may specify the opposite bit at this next
coordinate, and might even conflict there. The algorithm
tests both child completions before the conflict test,
before choosing the recursive bit, and before
the child-budget filter. Thus none of these tests can
prevent the successful candidate check. This is the exact
ordering needed in the first-success argument.
\end{proof}

\section{Running time}\label{sec:complexity}

\begin{lemma}[Exact computation of a transition]\label{lem:transition-time}
A \emph{transition} appends one assigned bit, updates the
prediction state, and forms the corresponding reduced
residual pair. Each transition, the construction or check
of one completion candidate, and the generation of the next
edge selection or predictor collection take $O(N^4)$ bit
operations on arbitrary processed histories of length at
most $v$.
\end{lemma}
\begin{proof}
Let $D\le v$ be the number of departures processed so far.
Represent all voting weights with common denominator
$2^D$, writing $\omega_e=a_e/2^D$ and initially $a_e=1$.
Nondepartures leave them unchanged. On a departure increase
$D$ by one. Multiply a partial predictor's numerator by
$4,0,2$ according as it specifies the assigned bit, specifies
its opposite, or leaves the variable unspecified. Multiply
a biased predictor's numerator by $3$ or $1$.
With the doubled denominator these operations implement
exactly~\eqref{eq:voting-update}. Thus $0\le a_e\le4^v$.

Compare votes using the integers
$4\sum_e a_e\pi_{e,u}(0)$ and
$4\sum_e a_e\pi_{e,u}(1)$. The factor four clears every
vote fraction's denominator; the common denominator
$2^D$ cancels in the comparison. Each sum is at most
$4K4^v\le2^{2v+B+2}$ and hence uses $O(v+B)$ bits.
The sums, comparison, and numerator updates require
$O(K(v+B))$ bit operations, using binary addition and
multiplication by constants at most four. Computing
$B_{\CC}(u)$ takes $O(|\CC|)$ bit inspections with
incidence-vector storage. The departure counter uses
$O(\log(v+2))$ bits on these histories. These costs are
all $O(N^2)$ because $K,v\le N$ and $B=O(\log N)$.

Each residual family has at most its original number of
edges. Deleting a vertex or retaining edges and then
testing every pair for containment costs $O(N^2v)$ bit
operations on length-$v$ incidence vectors, hence $O(N^3)$.
For a selected family of at most $t\le B$ edges, its union
and candidate support take $O((t+1)v)$ bit operations.
Checking the candidate against every original edge takes
$O((|\HH|+|\LL|)v)=O(N^2)$ bit operations.
Increasing index lists generate each edge selection or
predictor collection once. There are at most $N$ indices
in such a list, each using $O(\log(N+2))$ bits; incrementing
or resetting them, including moving to the next allowed
length, takes $O(N\log(N+2))$ bit operations. Allowing
also for the binary indices used to access stored vectors,
all these bounds are covered by $O(N^4)$. The argument
does not assume feasibility or the departure budget.
\end{proof}

\begin{lemma}[Running time]\label{lem:running-time}
Algorithm~\ref{alg:search} uses
\[
 2^{O(B^{3/2})}N^{O(1)}
 \le 2^{O((\log N)^{3/2})}
 =N^{O(\sqrt{\log N})}
\]
bit operations on inputs reaching its recursive part;
preprocessing takes polynomial time. On all inputs its time
is also at most
\begin{equation}\label{eq:time-edge-count}
 2^{O((\log\mu)^{3/2})}(n+1)^{O(1)}.
\end{equation}
\end{lemma}
\begin{proof}
Redundancy, endpoint, intersection, and edge-size tests
require polynomially many scans, comparisons, and elementary
set operations on the explicit input. Witness construction
in those tests is polynomial time as well. There are at
most $N$ generating triples for partial predictors, each
describing at most $v\le N$ coordinates. Generating,
comparing, deduplicating and indexing them is polynomial.
The parameters are formed by integer arithmetic: bit
lengths give $B$, integer square-root comparison gives $t$,
and $S$ has polynomial bit length.

For $m\ge1$, the number of subfamilies of an $m$-edge
family of size at most $t$ is at most
$\sum_{j=0}^{t}m^j\le(t+1)\max\{1,m\}^t$; terms with
$j>m$ can be omitted. Since $|\HH|,|\LL|\le R<2^B$,
each call to $\Complete$ tests at most
$2(t+1)2^{Bt}$ candidates. Each candidate is formed and
checked by polynomially many operations on the input.
Thus one completion call costs $2^{O(Bt)}N^{O(1)}$,
including the cost of generating its edge selections one at a time. Empty
selections and complete prefixes are covered by the same
estimate.

Each invoked search call performs at most two completion
calls. Outside those tests it has at most one transition,
each of polynomial bit complexity by Lemma~\ref{lem:transition-time}.
Lemma~\ref{lem:call-count} bounds the number of invoked
calls over all collections by $2^{O(B^{3/2})}$. Each outer
collection invokes a root, so this bound also pays for the
outer loop and its initialization. Multiplying by the
per-call bound and using $Bt=O(B^{3/2})$ gives
\begin{equation}\label{eq:timeB}
 T\le2^{O(B^{3/2})}N^{O(1)}.
\end{equation}
There is no assumption here that the input is nondual;
the call bound counts the single recursive path for every enumerated collection.

Lemma~\ref{lem:predictor-size} gives $B=O(\log N)$ and
$B=O(\log\mu)$. Moreover,
\[
 N\le2+n+(n+1)(|\HH|+|\LL|)\le(n+1)\mu.
\]
Substitution into~\eqref{eq:timeB} and absorption of
$\mu^{O(1)}$ into $2^{O((\log\mu)^{3/2})}$ proves
\eqref{eq:time-edge-count}. Polynomial preprocessing obeys
that bound even when it decides the input before $B$ is
formed. Finally, $N^{O(1)}$ is absorbed into the claimed
$N$-based exponential, since $\log N=O((\log N)^{3/2})$.
\end{proof}

\begin{remark}[Optimizing the parameter choice]\label{rem:parameter-balance}
For any integer $1\le t\le B$, with
$S=\lceil8B/t\rceil+2$ and the same search rule, the
preceding estimates have exponent majorant
\[
 \Psi_B(t)=Bt+B^2/t+B.
\]
The completion tests contribute $Bt$; the collection and
depth records contribute $O(B+B^2/t)$. The inequality
\[
 Bt+B^2/t\ge2B^{3/2}
\]
follows from $(\sqrt{Bt}-\sqrt{B^2/t})^2\ge0$ and is
balanced at $t=\sqrt B$. Thus $t=\lceil\sqrt B\rceil$
minimizes the order of this majorant and gives
$\Theta(B^{3/2})$. Merely retuning $t$ in these estimates
does not give a better exponent. This limits the displayed
completion and collection-count estimates; it is not a
lower bound on the algorithm's actual time or on duality
testing. The constants are asymptotic; no practical speed
improvement is claimed.
\end{remark}

Theorem~\ref{thm:one-phase} follows from
Lemmas~\ref{thm:search-correct} and~\ref{lem:running-time}.

\section{Refining the search with two prediction phases}\label{ii:intro}
The one-phase search covers all departures at a failed
canonical prefix. We improve it using  a second phase, with the same representation
and completion formulas. The first phase augments the
voting pool by an independent classification pool.
The second phase uses a mixture of full predictors
associated with original input edges. Their state,
recursive choices, and analysis below establish the
running-time and witness assertions of
Theorem~\ref{thm:main}; Sections~\ref{sec:space}
and~\ref{sec:limited} establish its remaining assertions.

\paragraph{How the extra phase improves the balance.}
Classification separates phase-I steps into rare and common
steps before their bits are assigned. The switch occurs
after $k=\Theta(B/\log B)$ rare departures of one sign.
Private edges for these departures supply a family of
accurate comparison predictors for phase~II. Their small
mean loss bounds the number of confident phase-II
departures by $O(B/\log B)$. We therefore need to cover
only $O(B/\log B)$ departures: the rare phase-I ones and
the confident phase-II ones. Common phase-I departures
are recorded by their indices among common steps, and
uncertain phase-II bits are recorded literally. This changes
the main competing costs from $Bt+B^2/t$ to
$Bt_\star+B^2/(t_\star\log B)$.

\subsection{Shared objects and new parameters}\label{ii:parameters}
The preprocessing, active universe, variable order, original
families $\HH,\LL$, partial-predictor set $\EE$, and numbers
$R,K,B,n,\mu,N$ are those of Sections~\ref{subsec:preprocessing}
and~\ref{subsec:params}. They are formed once after preprocessing passes. In
particular, Lemma~\ref{lem:predictor-size} applies.
The new selection bound $t_\star$ and collection cap
$S_\star$ below are used by the refined algorithm;
$t,S$ remain the parameters of the one-phase algorithm.
Set
\begin{align}
 \lambda&=\ceil{\log(B+1)},&
 t_\star&=\ceil{\sqrt{B/\lambda}},&
 k&=\ceil{B/\lambda},& Q&=2^{t_\star},&
 d&=\ceil{9B/t_\star},\label{ii:params}\\
 b_0&=\ceil{\lambda/3},&g_0&=\ceil{\lambda/5},&
 \beta&=2^{-b_0},&\gamma&=2^{-g_0},&
 \eta&=d/k.\label{ii:smoothing}
\end{align}
Since $B\ge2$ and $1\le\lambda\le B$, these are well
defined, with $1\le t_\star\le B$, $k\ge1$, $Q\ge2$,
and $0<\beta,\gamma\le1/2$. Put $h_0=3\beta+\eta b_0$.
The algorithm tests the rational condition
\begin{equation}\label{ii:guard}
 h_0\le\gamma/2.
\end{equation}
This test is performed once, before the recursive searches.
When it fails, enumerate all assignments on $U$ and check
for a gap. Lemma~\ref{ii:lem:guard} below proves that this
branch has polynomial cost in the original input size.
When it holds, define
\begin{equation}\label{ii:caps}
 \begin{split}
 J_{\max}&=20BQ^2,\qquad
 A_{\max}=\ceil{2B/\gamma},\qquad
 C_{\max}=\ceil{2B/g_0},\\
 S_\star&=\ceil{(2k+C_{\max})/t_\star}+2.
 \end{split}
\end{equation}

Write $\Complete_\star(a)$ for Algorithm~\ref{alg:complete}
with its selection limit $t$ replaced by $t_\star$.
It uses the same $X^+,X^-$ formulas and checks each
candidate against~\eqref{eq:gap}. There is no other change
to that subroutine. In particular, it fails at the empty
prefix by Remark~\ref{rem:empty-completion}, and succeeds
at a complete feasible prefix.

\section{Prediction rules, state, and the two-phase algorithm}
\label{ii:algorithm-section}
\subsection{Phase I: voting, classification, and the switch}
\label{ii:phase1}
The voting predictors $\mathcal V$, fractions $\pi_{e,u}$,
preference~\eqref{eq:voting}, and departure updates
\eqref{eq:voting-update} are unchanged during phase~I.
Each voting weight is initially one. Classification uses
a separate copy of every $\rho\in\EE$, with independent
weight $c_\rho$, initially one. It also includes a
\emph{sentinel}: a predictor specifying no coordinate,
whose weight remains one. The sentinel is absent from
the voting pool. Before assigning the next variable $u$,
compute its voting preference $\delta$ and
\begin{equation}\label{ii:classification-sums}
 W=1+\sum_{\rho\in\EE}c_\rho,\qquad
 w=\sum_{\substack{\rho\in\EE:\,u\in\dom(\rho)\\
                              \rho(u)=1-\delta}}c_\rho.
\end{equation}
Call the step \emph{rare} if $Q^2w\le W$, and
\emph{common} otherwise. This classification uses only
the current state and $u$, before the assigned bit is
chosen. After assigning $b$, update the classification
weights by
\begin{equation}\label{ii:classification-update}
 c'_\rho=\begin{cases}
 0,&u\in\dom(\rho),\ \rho(u)\ne b,\\
 Qc_\rho,&\text{the step is rare},\ b\ne\delta,
                         \ u\in\dom(\rho),\ \rho(u)=b,\\
 c_\rho,&\text{otherwise}.
 \end{cases}
\end{equation}
Thus a consistent predictor gains a factor $Q$ whenever
it specifies a rare departure, whereas contradicted
predictors lose all classification weight. Voting weights
and classification weights are updated independently,
over their entire pools, irrespective of membership in
the fixed collection $\CC$.

The counters $n_0,n_1$ count rare phase-I departures of
the indicated assigned values. The counter $j$ counts
common phase-I steps, and $M_c$ counts common phase-I
departures. All start at zero. The index of a common step
among common steps is the value of $j$ after its increment;
it is not generally the variable's position. When an
increment first makes $n_b=k$, finish all updates for
that step in phase~I, set the \emph{switch sign} $s=b$,
and begin phase~II at the following coordinate. There
is at most one switch. All phase-I weights and counters
are frozen after it.

\subsection{Phase II: full predictors and their mixture}
\label{ii:phase2}
If $s=1$, use a full predictor for each original $E\in\HH$;
if $s=0$, use one for each original $T\in\LL$. Their labels are
\begin{align}
 f_E(u)&=\begin{cases}0,&u\in E,\\1,&u\notin E,\end{cases}
                                  &&(E\in\HH),\label{ii:eq:fullH}\\
 f_T(u)&=\begin{cases}1,&u\in T,\\0,&u\notin T,\end{cases}
                                  &&(T\in\LL).\label{ii:eq:fullL}
\end{align}
Let $\mathcal G_1=\HH$ and $\mathcal G_0=\LL$. A full
predictor index $e$ ranges over $\mathcal G_s$, whereas
$\rho\in\EE$ always denotes a partial predictor.
For $u\in U$, $b\in\{0,1\}$, and $e\in\mathcal G_s$,
define the fixed \emph{smoothed forecast}
\begin{equation}\label{ii:forecast}
 q_{e,u}(b)=\begin{cases}1-\beta,&b=f_e(u),\\
                         \beta,&b\ne f_e(u).\end{cases}
\end{equation}
At the switch initialize $z_e=1$ for every
$e\in\mathcal G_s$. Initialization does not test agreement
with the phase-I prefix: these full predictors are used
only on phase-II coordinates. At the next variable $u$, the
\emph{mixture forecast} is
\begin{equation}\label{ii:eq:mixture}
 p(b)=\frac{\sum_{e\in\mathcal G_s}z_eq_{e,u}(b)}
            {\sum_{e\in\mathcal G_s}z_e},\qquad b\in\{0,1\}.
\end{equation}
All weights remain positive because every forecast fraction
is positive. Hence the denominator is positive, and
$p(0)+p(1)=1$. These are deterministic fractions, not
random choices. The family and label functions remain
fixed; only the weights change.

A phase-II step is \emph{uncertain} if both
$p(0),p(1)\ge\gamma$; its preference is $\delta=s$.
Otherwise it is \emph{confident}, and its preference
is the bit with larger forecast fraction. This bit
is unique: the smaller fraction is less than
$\gamma\le1/2$. After assigning $b$, perform the update
\begin{equation}\label{ii:mixture-update}
 z'_e=z_eq_{e,u}(b)\qquad(e\in\mathcal G_s)
\end{equation}
on every uncertain step and on every confident departure.
On a confident nondeparture leave all $z_e$ unchanged.
The counter $A$ counts uncertain steps and $C$ counts
confident departures. Both start at zero at the switch.
Thus $A+C$ is exactly the number of phase-II updates.
The scalar $C$ is distinct from the collection $\CC$.

\subsection{State and budgets}\label{ii:state}
Use the state vector
\begin{equation}\label{ii:state-vector}
 \Sigma^\star=(\varphi,s,\boldsymbol\omega,\mathbf c,
                     n_0,n_1,j,M_c,\mathbf z,A,C),
\end{equation}
where $\varphi\in\{\mathrm I,\mathrm{II}\}$ is the phase,
$s\in\{\bot,0,1\}$ is the switch sign, and the remaining
components are the weights and counters just defined.
Before the switch $s=\bot$ and $\mathbf z$ is the empty
vector. The initial state is
\begin{equation}\label{ii:initial-state}
 \Sigma^\star_0=(\mathrm I,\bot,\mathbf1_K,\mathbf1_R,
                              0,0,0,0,(),0,0).
\end{equation}
Here $\mathbf1_m$ is the length-$m$ all-one vector and
$()$ denotes an empty vector. At a switch, replace
$\mathbf z$ by the all-one vector indexed by
$\mathcal G_s$ and set $A=C=0$. State updates always
act on a separate copy of the parent state. They process
one assigned bit and depend only on the prefix, not on
how a collection allowed that bit.

For every invoked call impose the budgets
\begin{equation}\label{ii:budgets}
 j\le J_{\max},\qquad M_c\le8B,\qquad
 A\le A_{\max},\qquad C\le C_{\max}.
\end{equation}
All counters are nonnegative. Before the switch $A=C=0$.
The switch rule itself keeps both $n_b<k$ in phase~I;
after a switch one equals $k$ and the other is less than
$k$, and both remain frozen. No separate budget on them
is needed. The constant $8B$ bounds common phase-I
departures only; no such budget is imposed on all
phase-II departures.

\subsection{Overall algorithm and recursive subroutines}
The candidate and collection enumeration orders are those
of Section~\ref{sec:algorithm}. Residuals still use
\eqref{eq:residual}, and their children use
\eqref{eq:child0}--\eqref{eq:child1}. The fixed collection
satisfies $\CC\subseteq\EE$, $|\CC|\le S_\star$.

\begin{procedure}{Two-phase duality test $\SearchTwo(\HH,\LL)$}
\label{ii:alg:search}
\begin{algorithmic}[1]
\Require The reduced explicit input pair on $U_0$.
\Ensure A distinguishing assignment, or $\textnormal{\textsc{dual}}$.
\State Perform the preprocessing of Section~\ref{subsec:preprocessing}; return its answer if it decides the input.\label{ii:line:preprocess}
\State Form the shared objects and parameters~\eqref{ii:params}--\eqref{ii:smoothing}; compute $h_0=3\beta+(d/k)b_0$.\label{ii:line:parameters}
\If{condition~\eqref{ii:guard} fails}\label{ii:line:exception}
 \State Enumerate $X\subseteq U$; return the first gap, extended by zero outside $U$, or return $\textnormal{\textsc{dual}}$ if none exists.\label{ii:line:brute}
\EndIf
\State Form the caps~\eqref{ii:caps}.
\ForAll{$\CC\subseteq\EE$ with $|\CC|\le S_\star$}\label{ii:line:collections}
 \State Initialize a fresh state $\Sigma^\star_0$ by~\eqref{ii:initial-state}.
 \State $x\gets\ExploreTwo(\HH,\LL,\varepsilon,\Sigma^\star_0,\CC)$.
 \State \textbf{if} $x\ne\textnormal{\textsc{not\_found}}$ \textbf{then} restore its original vertex names, extend by zero outside $U$, and \Return $x$.
\EndFor
\State \Return $\textnormal{\textsc{dual}}$.
\end{algorithmic}
\end{procedure}

At a phase-I parent let $\tau\in\{\textnormal{rare},
\textnormal{common}\}$ be its classification. At a phase-II
parent let $\tau\in\{\textnormal{uncertain},
\textnormal{confident}\}$ be its classification. Both
$\delta$ and $\tau$ are computed before choosing the bit.

\begin{procedure}{Two-phase recursion $\ExploreTwo(\HH_a,\LL_a,a,\Sigma^\star,\CC)$}
\label{ii:alg:explore}
\begin{algorithmic}[1]
\Require Residuals are~\eqref{eq:residual}; $\Sigma^\star$ is the state after $a$; $\CC$ agrees with $a$; budgets~\eqref{ii:budgets} hold.
\Ensure An original gap or $\textnormal{\textsc{not\_found}}$.
\State \textbf{if} an empty edge belongs to either residual family \textbf{then} \Return $\textnormal{\textsc{not\_found}}$.\label{ii:line:empty}
\If{$|a|=v$}
 \State \textbf{if} $P_1(a)$ is a gap \textbf{then} \Return $P_1(a)$.
 \State \Return $\textnormal{\textsc{not\_found}}$.
\EndIf
\For{$b=0,1$, in this order}\label{ii:line:completions}
 \State $x\gets\Complete_\star(ab)$.
 \State \textbf{if} $x\ne\textnormal{\textsc{fail}}$ \textbf{then} \Return $x$.
\EndFor
\State $u\gets u_{|a|+1}$.
\If{$\varphi=\mathrm I$}
 \State Compute $\delta$ by~\eqref{eq:voting} and $\tau$ by~\eqref{ii:classification-sums}.
\Else
 \State Compute $p(0),p(1)$ by~\eqref{ii:eq:mixture}, then $\delta,\tau$ as in Subsection~\ref{ii:phase2}.
\EndIf
\State $B_{\CC}(u)\gets\{\rho(u):\rho\in\CC,\ u\in\dom(\rho)\}$.
\State \textbf{if} $B_{\CC}(u)=\{0,1\}$ \textbf{then} \Return $\textnormal{\textsc{not\_found}}$.\label{ii:line:conflict}
\State $D\gets B_{\CC}(u)$ if nonempty; otherwise $D\gets\{0,1\}$ if $\tau$ is common or uncertain, and $D\gets\{\delta\}$ otherwise.\label{ii:line:allowed}
\ForAll{$b\in D$, in increasing order}
 \State $\Sigma_b^\star\gets\UpdateTwo(\Sigma^\star,u,b,\delta,\tau)$.
 \If{$\Sigma_b^\star$ satisfies~\eqref{ii:budgets}}\label{ii:line:budget}
  \State Form the residual pair for $ab$ by~\eqref{eq:child0}--\eqref{eq:child1}.\label{ii:line:child-pair}
  \State $x\gets\ExploreTwo(\HH_{ab},\LL_{ab},ab,\Sigma_b^\star,\CC)$.\label{ii:line:recursive-call}
  \State \textbf{if} $x\ne\textnormal{\textsc{not\_found}}$ \textbf{then} \Return $x$.
 \EndIf
\EndFor
\State \Return $\textnormal{\textsc{not\_found}}$.
\end{algorithmic}
\end{procedure}

\begin{procedure}{Two-phase state update $\UpdateTwo(\Sigma^\star,u,b,\delta,\tau)$}
\label{ii:alg:update}
\begin{algorithmic}[1]
\Require The parent state and the preference and classification computed from it.
\Ensure The state after appending $b$, without changing the parent.
\State Copy $\Sigma^\star$ to $\Sigma'$; primes denote its components.\label{ii:line:copy}
\If{$\varphi=\mathrm I$}
 \State Update every $\omega'_e$ by~\eqref{eq:voting-update} and every $c'_\rho$ by~\eqref{ii:classification-update}.\label{ii:line:phase1-updates}
 \If{$\tau=\textnormal{common}$}
  \State $j'\gets j+1$; \textbf{if} $b\ne\delta$ \textbf{then} $M'_c\gets M_c+1$.
 \Else
  \State \textbf{if} $b\ne\delta$ \textbf{then} $n'_b\gets n_b+1$.
 \EndIf
 \If{$n'_b=k$}
  \State $\varphi'\gets\mathrm{II}$; $s'\gets b$; $\mathbf z'\gets\mathbf1_{|\mathcal G_b|}$ indexed by $\mathcal G_b$; $A'\gets0$; $C'\gets0$.\label{ii:line:switch}
 \EndIf
\Else
 \If{$\tau=\textnormal{uncertain}$ or $b\ne\delta$}
  \State $z'_e\gets z_eq_{e,u}(b)$ for every $e\in\mathcal G_s$.\label{ii:line:phase2-update}
 \EndIf
 \State \textbf{if} $\tau=\textnormal{uncertain}$ \textbf{then} $A'\gets A+1$.
 \State \textbf{if} $\tau=\textnormal{confident}$ and $b\ne\delta$ \textbf{then} $C'\gets C+1$.
\EndIf
\State \Return $\Sigma'$.
\end{algorithmic}
\end{procedure}

Components not explicitly changed keep their copied values.
In particular the switch-triggering step updates only the
phase-I weights, and all later steps leave those weights
and counters frozen. Both child completion tests precede
conflict and budget restrictions. Unlike $\Explore$ in
Algorithm~\ref{alg:explore}, $\ExploreTwo$ can invoke two recursive
children at common phase-I or uncertain phase-II steps.

\section{Canonical paths and structural facts}\label{ii:structural-section}
Assuming a gap exists, define the \emph{two-phase canonical
feasible path} by starting at $\varepsilon,\Sigma^\star_0$
and following the current preference if that child is
feasible, taking its opposite otherwise. After each chosen
bit apply $\UpdateTwo$. This definition uses neither a
collection nor the budgets, and ignores completion tests.
It is an analytical definition;
the algorithm never queries feasibility. Every departure
on this path is forced, and the path has a feasible prefix
at every depth through $v$. In the analysis of the
refined algorithm below, ``the canonical path'' means
this two-phase path.

\begin{lemma}[Private and opposing edges on the new path]\label{ii:private}
Fix a canonical prefix $a$ and one gap $X$ extending it.
For each departure assigning one at $i\le|a|$ there is
$E_i\in\HH$ with $E_i\cap X=\{i\}$; for each departure
assigning zero at $j\le|a|$ there is $T_j\in\LL$ with
$T_j\setminus X=\{j\}$. Their partial predictors agree
with $a$.
\end{lemma}
\begin{proof}
The argument of Lemma~\ref{lem:private} uses only that
the preferred child of a departure is infeasible. That
property also holds on the new canonical path. Explicitly,
removing $i$ from $X$ extends the infeasible preferred-zero
child and still avoids every $\LL$-edge, so some $E_i$
is met only at $i$. Adding $j$ to $X$ extends the
infeasible preferred-one child and still meets every
$\HH$-edge, so some $T_j$ has $j$ as its only element
outside $X$. The corresponding partial assignments agree
with $X$, hence with $a$. All choices use the same $X$.
\end{proof}

\begin{corollary}[Opposing edges]\label{ii:opposing}
For private edges at the same gap $X$ supplied by
Lemma~\ref{ii:private},
$\varnothing\ne E_i\cap T_j\subseteq\{i,j\}$.
Consequently $j\in E_i$ or $i\in T_j$.
\end{corollary}
\begin{proof}
The intersection is nonempty by~\eqref{eq:intersection}.
An element of it that belongs to $X$ is $i$, and one
outside $X$ is $j$, exactly as in
Corollary~\ref{cor:opposing}.
\end{proof}

\begin{lemma}[Grouping for the new completion test]\label{ii:grouping}
If $a$ is a canonical prefix with $\Complete_\star(a)$
failing, every nonempty group of at most $t_\star$
departure coordinates assigned the same bit has a partial
predictor in $\EE$ agreeing with the entire prefix and
specifying that bit at every coordinate of the group.
\end{lemma}
\begin{proof}
Apply the proof of Lemma~\ref{lem:grouping} using
Lemma~\ref{ii:private} at one fixed gap extension $X$.
The only use of the numerical parameter $t$ there is
that the selected private-edge family has at most $t$
members and its candidate is tested. Here the family has
at most $t_\star$ members, so $\Complete_\star$ tests it.
The same upper-candidate and lower-candidate arguments
therefore give the required predictor, including agreement
with every assigned prefix bit. No phase-specific
prediction property is used in those arguments.
\end{proof}

\begin{lemma}[Phase-I voting bounds]\label{ii:phase1-voting}
Every phase-I canonical prefix, including the step that
ends phase~I, has fewer than $8B$ departures. Every partial
predictor agreeing with a phase-I prefix specifies values
at at most $B$ departure coordinates of that prefix.
\end{lemma}
\begin{proof}
Until the switch, the preference and voting updates are
those of the one-phase algorithm; classification does not
change either. Thus the prefix bits and voting weights
on this initial segment coincide with those of the path used in
Lemma~\ref{lem:voting}, through the switch-triggering
step if it occurs. Its departure bound applies.
The consistent-predictor bound in that lemma holds for
arbitrary assigned histories using these voting updates,
so it applies here as well.
\end{proof}

\section{Phase-I classification bounds}
\begin{lemma}[Phase-I classification bounds]
\label{ii:lem:classification}
Along the canonical feasible path:
\begin{enumerate}[label=(\roman*)]
\item Every partial predictor $\rho\in\EE$ agreeing with a phase-I
prefix specifies values at at most
\[
d=\ceil{9B/t_\star}
\]
rare-departure coordinates of that prefix.

\item There are at most
\[
J_{\max}=20BQ^2
\]
common phase-I steps, and fewer than $8B$ of them
are departures.

\item There are at most $2k$ rare phase-I departures,
including the switch-triggering step if a switch occurs.
\end{enumerate}
These bounds remain valid at later prefixes, with
the phase-I counts retained unchanged after the switch.
\end{lemma}

\begin{proof}
We index all phase-I rounds, including nondepartures,
by $r=1,2,\ldots$.
Let $c_\rho(r)$ be the classification weight of
$\rho\in\EE$ after processing round $r$, and define
\[
W(r):=1+\sum_{\rho\in\EE}c_\rho(r).
\]
The additional one is the sentinel's weight.
Initially,
\[
c_\rho(0)=1,
\qquad
W(0)=R+1\le K.
\]
All weights remain nonnegative, and the sentinel
always retains weight one. Hence
\[
W(r)\ge1.
\]

Let $\delta_r$ and $b_r$ denote the preferred and
assigned values at round $r$.
Before assigning $b_r$ at variable $u_r$, define
\[
w(r):=
\sum_{\substack{\rho\in\EE:\,
                 u_r\in\dom(\rho)\\
                 \rho(u_r)=1-\delta_r}}
c_\rho(r-1).
\]
Thus $W(r)$ denotes a total after round $r$, whereas
$w(r)$ is computed from the weights before that round.
The round is rare precisely when
\[
Q^2w(r)\le W(r-1);
\]
otherwise it is common.

\paragraph{Changes in the total classification weight.}
Suppose round $r$ is a rare departure.
Then $b_r=1-\delta_r$, so $w(r)$ is exactly the
weight, before the update, of predictors specifying
the assigned value.
The update deletes predictors specifying the opposite
value and multiplies by $Q$ the weights of predictors
specifying $b_r$.
Therefore
\[
\begin{aligned}
W(r)
&=
W(r-1)
-
\sum_{\substack{\rho\in\EE:\,
                 u_r\in\dom(\rho)\\
                 \rho(u_r)\ne b_r}}
c_\rho(r-1)
+(Q-1)w(r)\\
&\le W(r-1)+(Q-1)w(r)\\
&\le W(r-1)
       \left(1+\frac{Q-1}{Q^2}\right)\\
&\le W(r-1)(1+1/Q).
\end{aligned}
\]
The second inequality uses the definition of a rare
round. Thus
\begin{equation}\label{ii:eq:rare-growth}
W(r)\le W(r-1)(1+1/Q)
\qquad\text{on a rare departure}.
\end{equation}

On every other round, no classification weight is
increased: each weight is either retained or set
to zero. Consequently,
\[
W(r)\le W(r-1)
\qquad\text{on every other round}.
\]

Let $L(r)$ be the number of rare departures among
the first $r$ phase-I rounds.
Lemma~\ref{ii:phase1-voting} gives $L(r)<8B$.
Multiplying the preceding round-by-round bounds yields
\[
1\le W(r)
\le W(0)(1+1/Q)^{L(r)}
\le K(1+1/Q)^{8B}.
\]
Since $Q\ge2$ and $\log(1+1/Q)<1$,
\begin{equation}\label{ii:eq:classification-total-bound}
\log W(r)
\le \log K+8B\log(1+1/Q)
\le9B.
\end{equation}

\paragraph{Proof of (i).}
Fix a phase-I prefix of length $r$ and a partial
predictor $\rho$ agreeing with this prefix.
Let $d_\rho(r)$ be the number of rare-departure
coordinates among the first $r$ rounds at which
$\rho$ specifies a value.

Because $\rho$ agrees with the entire prefix, it
is never contradicted on these rounds, so its weight
is never set to zero.
At each rare departure whose variable belongs to
$\dom(\rho)$, its specified value equals the assigned
value, and its classification weight is multiplied
by $Q$.
At every other round its classification weight is
unchanged.
Starting from weight one, it therefore has weight
\[
c_\rho(r)=Q^{d_\rho(r)}.
\]
This is one nonnegative summand of $W(r)$, so
\[
Q^{d_\rho(r)}\le W(r).
\]
Taking base-two logarithms and using
$\log Q=t_\star$ and~\eqref{ii:eq:classification-total-bound},
we obtain
\[
t_\star\,d_\rho(r)\le9B.
\]
Hence
\[
d_\rho(r)\le\frac{9B}{t_\star}
\le\ceil{\frac{9B}{t_\star}}=d.
\]

\paragraph{Proof of (ii).}
Consider a common round $r$ that is a nondeparture.
Here $b_r=\delta_r$.
The predictors contributing to $w(r)$ specify
$1-\delta_r$, so they are contradicted by the
assigned value and their weights are set to zero.
No classification weight is increased on this round.
Thus
\[
W(r)=W(r-1)-w(r).
\]
Since the round is common,
$w(r)>W(r-1)/Q^2$, and therefore
\[
W(r)<W(r-1)(1-Q^{-2}).
\]

Let $a(r)$ count common nondepartures among the first
$r$ phase-I rounds.
Rare departures increase the total by at most the
factor $1+1/Q$, common nondepartures decrease it by
at least the factor just established, and all other
rounds are nonincreasing.
Rare departures and common nondepartures are disjoint types of rounds.
Multiplying their respective bounds gives
\[
1\le W(r)
\le K(1+1/Q)^{L(r)}(1-Q^{-2})^{a(r)}
\le K(1+1/Q)^{8B}(1-Q^{-2})^{a(r)}.
\]
Taking natural logarithms and rearranging,
\[
a(r)\bigl[-\ln(1-Q^{-2})\bigr]
\le \ln K+8B\ln(1+1/Q).
\]
We have $\ln K\le B$, because $\log K\le B$
and $\ln2<1$.
Also $\ln(1+x)\le x$ for $x\ge0$.
Since $Q\ge2$, it follows that
\[
a(r)\bigl[-\ln(1-Q^{-2})\bigr]
\le B+\frac{8B}{Q}
\le5B.
\]
Since $-\ln(1-x)\ge x$ for $0\le x<1$,
applying this inequality with $x=Q^{-2}$ yields
$a(r)\le5BQ^2$.

Every common round is either a nondeparture or a
departure.
By Lemma~\ref{ii:phase1-voting}, fewer than $8B$ rounds
of the entire first phase are departures.
Thus the number of common rounds is less than
\[
5BQ^2+8B
\le7BQ^2
<20BQ^2=J_{\max},
\]
where $Q^2\ge4$ was used in the first inequality.
This proves both assertions in (ii).

\paragraph{Proof of (iii).}
The counters $n_0,n_1$ count rare departures assigning
zero and one, respectively.
Phase~I ends as soon as either counter reaches $k$.

Before a switch, both counters are at most $k-1$,
so there have been at most $2k-2$ rare departures.
On the switch-triggering round, exactly one counter
increases to $k$, while the other remains at most
$k-1$.
Including this round, the total is therefore at most
\[
k+(k-1)=2k-1.
\]
If no switch occurs, both counters remain below $k$.
In all cases, the weaker bound $2k$ holds.

After the switch, the phase-I classification weights
and counters are frozen. A predictor agreeing with
a later prefix also agrees with its phase-I portion.
Thus all three bounds continue to apply to the
retained phase-I history.
\end{proof}

\section{Accurate comparison predictors after a switch}\label{ii:sec:switch-analysis}

\begin{lemma}[A switch of sign one]\label{ii:lem:switchone}
Suppose phase~I ends with a switch of sign $s=1$.
Let $I$ be the set of coordinates of its $k$ rare
departures assigning one, including the departure
that triggers the switch.

Let $r_*$ be the switch round. Fix a prefix $a$ of the canonical feasible
path with $|a|\ge r_*$ and a gap $X$ extending $a$.
For each $i\in I$, choose a private edge $E_i\in\HH$
relative to this same $X$, so that
\(
E_i\cap X=\{i\}.
\)
Consider the uniform distribution on the $k$ distinct
full predictors $f_{E_i}$ defined
in~\eqref{ii:eq:fullH}; that is, give each predictor
probability $1/k$.
Then:
\begin{enumerate}[label=(\roman*)]
\item At every phase-II coordinate within $a$
      assigned one, every predictor in this family
      predicts the assigned value correctly.

\item At every phase-II coordinate within $a$ where the canonical feasible path makes a departure assigning zero, the probability
      of an incorrect prediction under this uniform
      distribution is at most
      \[
      \eta=\frac{d}{k}.
      \]
\end{enumerate}
Both assertions hold simultaneously for the same
fixed family of predictors throughout the phase-II
portion of $a$.
The uniform distribution is used only in the analysis;
the algorithm does not sample from it.
\end{lemma}
\begin{proof}
First note that, since a switch of sign one occurs when the number
of rare phase-I departures assigning one reaches $k$,
we have
\[
|I|=k=\ceil{B/\lambda}\ge1.
\]
In particular, $I$ is nonempty.

Fix the prefix $a$ and the gap $X$ extending it.
For each $i\in I$, Lemma~\ref{ii:private} supplies
an edge $E_i\in\HH$ satisfying
\(
E_i\cap X=\{i\}.
\)
All these edges are chosen relative to the same $X$.
These edges are distinct.
Indeed, if $E_i=E_{i'}$, then
\[
\{i\}=E_i\cap X=E_{i'}\cap X=\{i'\},
\]
which implies $i=i'$.
Since $f_E$ assigns zero precisely to the variables
in $E$, distinct edges also give distinct full
predictors.
Thus
\[
\mathcal F:=\{f_{E_i}:i\in I\}
\]
contains exactly $k$ predictors, each of which is
present in the phase-II pool.
Let $\nu$ be the uniform distribution on $\mathcal F$,
so that $\nu(f_{E_i})=1/k$ for every $i\in I$.

\paragraph{Proof of (i).}
Let $u$ be a phase-II coordinate within $a$ assigned
one. Since $X$ extends $a$, we have $u\in X$.
For every $i\in I$, the coordinate $i$ was assigned
during phase~I, so $u\ne i$.
The identity $E_i\cap X=\{i\}$ consequently gives
$u\notin E_i$.
By~\eqref{ii:eq:fullH},
\[
f_{E_i}(u)=1.
\]
Thus every predictor in $\mathcal F$ predicts the
assigned value correctly at $u$.
This argument does not require the assignment at $u$
to be a departure.

\paragraph{Proof of (ii).}
Let $j$ be a phase-II coordinate within $a$ where
a departure assigns zero.
Because the path is canonical, the preferred value
one was rejected because its child prefix was
infeasible. Thus this departure is a forced zero.

By Lemma~\ref{ii:private}, there is an edge
$T_j\in\LL$, relative to the same $X$, with
\[
T_j\setminus X=\{j\}.
\]
Define
\[
S_j:=\{i\in I:f_{E_i}(j)\ne0\}.
\]
This set indexes exactly the comparison predictors
that err at coordinate $j$.
By~\eqref{ii:eq:fullH},
\[
i\in S_j
\quad\Longleftrightarrow\quad
j\notin E_i.
\]

For each $i\in I$, the coordinates $i$ and $j$
are departures assigning one and zero, respectively.
Their private edges were chosen relative to the
same gap $X$, so Corollary~\ref{ii:opposing} gives
\[
j\in E_i \quad\text{or}\quad i\in T_j.
\]
If $i\in S_j$, then $j\notin E_i$, and therefore
$i\in T_j$.
Hence
\[
S_j\subseteq I\cap T_j.
\]

We next bound $|I\cap T_j|$.
Consider the partial predictor $q_{T_j,j}$.
It assigns zero to $j$ and one to every other
variable in $T_j$.
Since $T_j\setminus X=\{j\}$, these specified values
agree with $X$.
As $X$ extends $a$, this predictor agrees with $a$
and therefore with the entire phase-I prefix
ending at the switch.

Every $i\in I\cap T_j$ is a rare phase-I departure
coordinate. It differs from $j$, which is a phase-II
coordinate, and lies in the domain of $q_{T_j,j}$.
Thus this predictor specifies values at all
$|I\cap T_j|$ of these rare-departure coordinates.
Lemma~\ref{ii:lem:classification}(i), applied at the
end of phase~I, gives
\[
|I\cap T_j|\le d.
\]
Consequently,
\[
|S_j|\le |I\cap T_j|\le d.
\]

Under the uniform distribution $\nu$, every predictor
has probability $1/k$. Therefore the probability
of an incorrect prediction at $j$ is
\[
\Pr_{f\sim\nu}[f(j)\ne0]
=\frac{|S_j|}{k}
\le\frac{d}{k}
=\eta.
\]
This proves (ii).

Finally, the gap $X$ and the edges $E_i$, $i\in I$,
were fixed throughout the proof.
For each forced-zero coordinate $j$, its auxiliary
edge $T_j$ may be chosen separately, but always
relative to this same $X$.
Neither the family $\mathcal F$ nor the distribution
$\nu$ changes with the coordinate being considered.
Thus both assertions hold simultaneously throughout
the phase-II portion of $a$.
\end{proof}

\begin{lemma}[A switch of sign zero]\label{ii:lem:switchzero}
Suppose phase~I ends with a switch of sign $s=0$.
Let $I$ be the set of coordinates of its $k$ rare
departures assigning zero, including the departure
that triggers the switch.

Let $r_*$ be the switch round. Fix a prefix $a$ of the canonical feasible
path with $|a|\ge r_*$ and a gap $X$ extending $a$.
For each $j\in I$, choose a private edge $T_j\in\LL$
relative to this same $X$, so that
\(
T_j\setminus X=\{j\}.
\)
Consider the uniform distribution on the $k$ distinct
full predictors $f_{T_j}$ defined
in~\eqref{ii:eq:fullL}; that is, give each predictor
probability $1/k$.
Then:
\begin{enumerate}[label=(\roman*)]
\item At every phase-II coordinate within $a$
      assigned zero, every predictor in this family
      predicts the assigned value correctly.

\item At every phase-II coordinate within $a$ where
      the canonical feasible path makes a departure
      assigning one, the probability of an incorrect
      prediction under this uniform distribution
      is at most
      \[
      \eta=\frac{d}{k}.
      \]
\end{enumerate}
Both assertions hold simultaneously for the same
fixed family of predictors throughout the phase-II
portion of $a$.
The uniform distribution is used only in the analysis;
the algorithm does not sample from it.
\end{lemma}
\begin{proof}
Fix $a,X$ and the private edges $T_j$, $j\in I$,
as in the statement.
The identities $T_j\setminus X=\{j\}$ imply that
these edges are distinct, so there are exactly $k$
comparison predictors.

If a phase-II coordinate $u$ is assigned zero,
then $u\notin X$ and $u\ne j$ for every $j\in I$.
Thus $u\notin T_j$, and consequently $f_{T_j}(u)=0$.
This proves (i).

Now let $i$ be a phase-II departure assigning one
along the canonical path.
Choose its private edge $E_i$ relative to $X$,
so that $E_i\cap X=\{i\}$.
If $f_{T_j}$ errs at $i$, then $i\notin T_j$.
Corollary~\ref{ii:opposing} therefore gives $j\in E_i$.

The partial predictor $p_{E_i,i}$ agrees with $X$,
hence with the phase-I prefix.
It specifies zero at every coordinate in $I\cap E_i$.
These are rare phase-I departures, so
Lemma~\ref{ii:lem:classification}(i) gives
$|I\cap E_i|\le d$.
Thus at most $d$ of the $k$ comparison predictors
err at $i$, giving error fraction at most $d/k=\eta$.

The same fixed $X$ and family $\{T_j:j\in I\}$
are used throughout, so both conclusions hold
simultaneously over the indicated coordinates.
\end{proof}

\begin{remark}\label{ii:rem:retrospective}
The private comparison predictors are not selected by the algorithm, and they need not be committed to at the switch. For each fixed prefix in the analysis, one selects a common extension $X$ and obtains one comparison family valid for the whole observed phase-II segment of that prefix. The mixture algorithm already includes every possible input-edge predictor. This retrospective choice is sufficient for the cumulative-loss bound below.
\end{remark}

\section{Analysis of phase II by log loss}\label{ii:sec:phase2-analysis}

\subsection{Per-update comparison loss}
For a predictor assigning forecast fraction $q$ to the assigned value, its base-two log loss is $-\log q$. Since $0<\beta\le1/2$,
\begin{equation}\label{ii:eq:smoothedloss}
 -\log(1-\beta)\le3\beta,
 \qquad -\log\beta=b_0.
\end{equation}
For the first inequality, integrate $(1-y)^{-1}$ over $[0,\beta]$ to get $-\ln(1-\beta)\le\beta/(1-\beta)\le2\beta$. Divide by $\ln2$ and use $2/\ln2<3$.

\begin{lemma}[Mean comparison loss at each update]
\label{ii:lem:update-loss}
Let $r_*$ be the switch round. Fix a prefix $a$ of the canonical feasible path
with $|a|\ge r_*$, and fix a gap $X$ extending $a$.
Let $s\in\{0,1\}$ be the switch sign.
Choose the $k$ private comparison predictors relative to this same $X$, as in Lemma~\ref{ii:lem:switchone}
if $s=1$, or Lemma~\ref{ii:lem:switchzero} if $s=0$. Denote the set of edge indices of the chosen family by $\mathcal P_{X,a}$,
so $|\mathcal P_{X,a}|=k$.

At every phase-II coordinate $u$ within $a$ where
the full-predictor weights are updated, let $b$ be
the value assigned by the canonical path. Then
\[
\frac1k\sum_{e\in\mathcal P_{X,a}}
       \bigl[-\log q_{e,u}(b)\bigr]
\le h_0:=3\beta+\eta b_0.
\]
The same fixed comparison family satisfies this
bound at every phase-II update within $a$.
\end{lemma}

\begin{proof}
Fix $a$, $X$, and the chosen family indexed by
$\mathcal P_{X,a}$ throughout the proof.
All logarithms are to base two.

By the forecast definition in Section~\ref{ii:phase2} and~\eqref{ii:eq:smoothedloss}, a correct label incurs loss $-\log(1-\beta)\le3\beta$, and an incorrect label incurs loss $-\log\beta=b_0$.

Fix any phase-II update coordinate $u$ (at which
the phase-II weights are updated) within $a$,
and let $b$ be the value assigned to $u$ by the
canonical feasible path (that is, \(b=\mathbf 1_X(u)\)).
Define
\[
\theta_u:=
\frac1k
\bigl|\{e\in\mathcal P_{X,a}:f_e(u)\ne b\}\bigr|.
\]
This is the fraction of comparison predictors
whose labels are incorrect at $u$.
We first show that $\theta_u\le\eta$.

\paragraph{Assigned value equal to the switch sign.}
Suppose $b=s$.
If $s=1$, Lemma~\ref{ii:lem:switchone}(i) says that
all comparison predictors correctly label every
phase-II coordinate assigned one.
If $s=0$, Lemma~\ref{ii:lem:switchzero}(i) gives
the corresponding assertion for coordinates
assigned zero.
Hence $\theta_u=0$ in either case.

\paragraph{Assigned value opposite to the switch sign.}
Suppose $b=1-s$.
If the round is uncertain, its preference is
$\delta=s$, so $b\ne\delta$.
If the round is confident, the fact that it is
an update round implies $b\ne\delta$:
confident nondepartures do not update the weights.
Thus, in either case, the canonical feasible path makes a departure at $u$.
Since the canonical feasible path takes the preferred
value whenever that child is feasible, the departure
$b\ne\delta$ implies that the preferred child is
infeasible. Hence this departure is forced.

If $s=1$, this is a departure assigning zero,
and Lemma~\ref{ii:lem:switchone}(ii) gives
$\theta_u\le\eta$.
If $s=0$, this is a departure assigning one,
and Lemma~\ref{ii:lem:switchzero}(ii) gives
$\theta_u\le\eta$.

\paragraph{Mean loss.}
Exactly a fraction $1-\theta_u$ of the comparison
predictors label $u$ correctly, and a fraction
$\theta_u$ label it incorrectly. Therefore
\[
\begin{aligned}
\frac1k\sum_{e\in\mathcal P_{X,a}}
       \bigl[-\log q_{e,u}(b)\bigr]
&=(1-\theta_u)\bigl[-\log(1-\beta)\bigr]
  +\theta_u b_0\\
&\le(1-\theta_u)3\beta+\theta_u b_0\\
&\le3\beta+\eta b_0
=h_0.
\end{aligned}
\]
The last inequality uses $0\le\theta_u\le1$,
$\theta_u\le\eta$, and $b_0\ge0$;
it does not require $\eta\le1$.

The prefix $a$, gap $X$, and family
$\mathcal P_{X,a}$ were fixed before choosing $u$.
The switch lemmas apply to that same family
simultaneously at all indicated coordinates.
Consequently, the mean-loss bound holds at every
phase-II update within $a$.
\end{proof}

\subsection{The exact mixture identity}
\begin{lemma}[Exact mixture identity and cumulative comparison loss]\label{ii:lem:mixture}
Fix a prefix $a$ of the canonical feasible path whose endpoint is at or beyond the switch. Let $s$ be its switch sign and put $\mathcal G_s=\HH$ if $s=1$, and $\mathcal G_s=\LL$ if $s=0$, with $m=|\mathcal G_s|$. List its phase-II update coordinates in order as $r_1<\cdots<r_q$, and let $b_h$ be the value assigned at $r_h$ by the canonical path. Write $q_{e,h}(b)=q_{e,r_h}(b)$ and let $p_h(b)$ be the mixture forecast immediately before that update. Then~\eqref{ii:eq:telescoping} below holds, and the cumulative losses
\[
 L_e=\sum_{h=1}^q-\log q_{e,h}(b_h),\qquad
 L_{\rm mix}=\sum_{h=1}^q-\log p_h(b_h)
\]
satisfy~\eqref{ii:eq:mixture-compare} and $L_{\rm mix}\le B+h_0q$. Empty update lists are allowed, with empty products one and empty sums zero.
\end{lemma}
\begin{proof}
Let $z_e(h)$ be predictor $e$'s weight after $h$ phase-II updates. Its initial weight is one and each update multiplies by its forecast fraction, so induction gives
\[
z_e(h)=\prod_{j=1}^h q_{e,j}(b_j).
\]
Define $Z_h=\sum_{e\in\mathcal G_s}z_e(h)$, with $Z_0=m$. All weights remain positive. No weight changes between updates, and the mixture definition~\eqref{ii:eq:mixture} therefore gives
\[
p_h(b_h)=\frac{\sum_e z_e(h-1)q_{e,h}(b_h)}{Z_{h-1}}
        =\frac{Z_h}{Z_{h-1}}.
\]
Multiplication cancels the intermediate total weights and yields
\begin{equation}\label{ii:eq:telescoping}
\prod_{h=1}^q p_h(b_h)
=\frac{Z_q}{m}
=\frac1m\sum_{e\in\mathcal G_s}\prod_{h=1}^q q_{e,h}(b_h).
\end{equation}
This argument concerns the actual update list along the fixed prefix; it does not require update coordinates to be chosen in advance. That matters because confident rounds are updated only when the assigned value is a departure.

By the loss definitions, each product in the last sum is $2^{-L_e}$. Taking negative logarithms and retaining a summand attaining the minimum loss gives
\begin{equation}\label{ii:eq:mixture-compare}
 L_{\rm mix}=\log m-\log\sum_{e\in\mathcal G_s}2^{-L_e}
 \le\log m+\min_{e\in\mathcal G_s}L_e.
\end{equation}
Indeed, if $L_{e_*}=\min_e L_e$, the sum is at least $2^{-L_{e_*}}$ and its negative logarithm is at most $L_{e_*}$. By Lemma~\ref{lem:predictor-size}, $1\le m\le R<K\le2^B$, so $\log m\le B$.

Fix a gap $X$ extending $a$ and choose the family indexed by $\mathcal P_{X,a}\subseteq\mathcal G_s$ exactly as in Lemma~\ref{ii:lem:update-loss}. That lemma uses one fixed family of $k$ predictors for every update of this prefix. Since the minimum is at most the average over any subfamily, interchanging finite sums gives
\[
\begin{aligned}
\min_{e\in\mathcal G_s}L_e
&\le\frac1k\sum_{e\in\mathcal P_{X,a}}L_e\\
&=\sum_{h=1}^q\frac1k\sum_{e\in\mathcal P_{X,a}}
             [-\log q_{e,h}(b_h)]
\le qh_0.
\end{aligned}
\]
The last inequality is Lemma~\ref{ii:lem:update-loss}. Substitution proves
\begin{equation}\label{ii:eq:upperloss}
 L_{\rm mix}\le B+h_0q.
\end{equation}
For $q=0$,~\eqref{ii:eq:telescoping} reads $1=m/m$, all losses are zero, and both loss bounds still hold.
\end{proof}

\subsection{Uncertain rounds and confident departures}
\begin{lemma}\label{ii:lem:phase2-counts}
Assume condition~\eqref{ii:guard} holds.
Fix a prefix $a$ of the canonical feasible path whose length
is at least the round at which phase~I ends.
Let $A$ count uncertain rounds and $C$ count confident
departures in the phase-II portion of $a$. Then
\begin{equation}\label{ii:eq:phase2counts}
 A\le2B/\gamma,\qquad C\le2B/g_0.
\end{equation}
\end{lemma}
\begin{proof}
Let $r_*$ be the round at which phase~I ends.
Fix a prefix $a$ of the canonical feasible path
with $|a|\ge r_*$.
Its phase-II portion consists of coordinates
$r_*+1,\ldots,|a|$.
Let $A$ count uncertain rounds and $C$ count confident
departures within this portion.
The weight-update rule updates precisely on these
two disjoint types of rounds.
Consequently, the number of phase-II updates is
\[
q=A+C.
\]

Let $L_{\rm mix}$ denote the mixture's cumulative
logarithmic loss over these update rounds.
Since $a$ is feasible, Lemma~\ref{ii:lem:mixture} applies and gives
\[
L_{\rm mix}\le B+h_0q
             =B+h_0(A+C).
\]
We obtain a lower bound by considering each type
of update separately.

\paragraph{Uncertain rounds.}
At an uncertain round, the mixture forecast satisfies
$p(0)\ge\gamma$ and $p(1)\ge\gamma$.
Let $b$ be the value assigned at this coordinate
by the canonical path.
Because $p(0)+p(1)=1$,
\[
p(b)=1-p(1-b)\le1-\gamma.
\]
The loss at this round is therefore at least
\[
-\log p(b)\ge-\log(1-\gamma).
\]
Moreover,
\(
-\ln(1-\gamma)
\ge\gamma.
\)
Converting to base-two logarithms and using $\ln2<1$,
we obtain
\[
-\log(1-\gamma)
\ge\frac{\gamma}{\ln2}
\ge\gamma.
\]
Thus each of the $A$ uncertain rounds contributes
at least $\gamma$ to $L_{\rm mix}$.

\paragraph{Confident departures.}
At a confident round, one forecast fraction is
strictly less than $\gamma$.
Since $\gamma\le1/2$ and the two fractions sum to one,
the other fraction is strictly greater than $1/2$.
The preference $\delta$ is the value with this
larger fraction.

At a confident departure, the canonical path assigns
$b\ne\delta$. Therefore
\[
p(b)<\gamma.
\]
The loss at this round consequently satisfies
\[
-\log p(b)>-\log\gamma=g_0,
\]
where the equality uses $\gamma=2^{-g_0}$.
In particular, each of the $C$ confident departures
contributes at least $g_0$ to $L_{\rm mix}$.

\paragraph{Combining the bounds.}
Summing the lower bounds over all update rounds gives
\[
\gamma A+g_0C
\le L_{\rm mix}
\le B+h_0(A+C).
\]
Rearranging,
\[
(\gamma-h_0)A+(g_0-h_0)C\le B.
\]

The numerical condition~\eqref{ii:guard} states that
$h_0\le\gamma/2$, and hence
\[
\gamma-h_0\ge\gamma/2.
\]
Also $g_0\ge1\ge\gamma$, so
\[
h_0\le\gamma/2\le g_0/2,
\qquad
g_0-h_0\ge g_0/2.
\]
Since $A,C\ge0$, it follows that
\[
\frac{\gamma}{2}A+\frac{g_0}{2}C\le B.
\]
Dropping either nonnegative summand and dividing
by the corresponding positive coefficient yields
\[
A\le\frac{2B}{\gamma},
\qquad
C\le\frac{2B}{g_0}.
\]
If no phase-II update occurs, then $A=C=0$,
and both bounds hold as well.
\end{proof}

\subsection{Why the numerical condition eventually holds}\label{ii:subsec:guard-analysis}
\begin{lemma}\label{ii:lem:guard}
Condition~\eqref{ii:guard} holds for every sufficiently large integer $B$. All instances violating~\eqref{ii:guard} have $v$ bounded by an absolute constant.
\end{lemma}
\begin{proof}
As $B\to\infty$,
\[
 \lambda=\Theta(\log B),\quad
 t_\star=\Theta(\sqrt{B/\lambda}),\quad
 k=\Theta(B/\lambda),\quad
 b_0,g_0=\Theta(\lambda).
\]
Since $\lambda=\Theta(\log B)$, both $B/\lambda$
and $\sqrt{B/\lambda}$ tend to infinity.
The inequality $x\le\ceil{x}<x+1$ therefore shows
that rounding these quantities up does not change
their asymptotic orders. More explicitly,
\[
 \eta=\frac{\ceil{9B/t_\star}}{\ceil{B/\lambda}}
 \le\frac{9B/t_\star+1}{B/\lambda}
 =\frac{9\lambda}{t_\star}+\frac{\lambda}{B}
 =O\!\left(\frac{\lambda^{3/2}}{\sqrt B}\right).
\]
The ceiling defining $\lambda$ gives $B+1\le2^\lambda<2(B+1)$. The other ceilings give the explicit inequalities
\[
 \tfrac12\,2^{-\lambda/3}<\beta\le2^{-\lambda/3},\qquad
 \tfrac12\,2^{-\lambda/5}<\gamma\le2^{-\lambda/5}.
\]
Combining the respective upper and lower bounds proves $\beta=\Theta(B^{-1/3})$ and $\gamma=\Theta(B^{-1/5})$.
Consequently
\begin{align}
 h_0&=O\!\left(B^{-1/3}+\frac{\lambda^{5/2}}{\sqrt B}\right),\label{ii:eq:h0asymp}\\
 \frac{h_0}{\gamma}
 &=O\!\left(B^{-2/15}+\frac{\lambda^{5/2}}{B^{3/10}}\right)=o(1).\label{ii:eq:guardratio}
\end{align}
Every fixed power of $\log B$ divided by a fixed positive power of $B$ tends to zero; this justifies both terms in~\eqref{ii:eq:guardratio} tending to zero. Thus an absolute $B_0$ exists beyond which condition~\eqref{ii:guard} always holds. On failure of~\eqref{ii:guard}, $B<B_0$, and Lemma~\ref{lem:predictor-size} gives
\[
 v\le2R=2(K-2)\le2^{B+1}-4<2^{B_0+1}.
\]
Enumerating all assignments on these variables of $U$ therefore costs an absolute constant number of assignment evaluations, each polynomial in the original input size.
\end{proof}

The algorithm never needs the value of $B_0$. It tests the rational condition~\eqref{ii:guard} directly. The integers $B$ and $\lambda$ are computable by bit lengths, and $t_\star$ is the least positive integer with $\lambda t_\star^2\ge B$. All other parameters use integer arithmetic or dyadic rationals.

\section{Invariants, covering, and correctness of the refined search}
\label{ii:correctness-section}

\begin{lemma}[Residual, state, and budget invariants]\label{ii:invariants}
Every invocation of $\ExploreTwo$ has the residual pair
\eqref{eq:residual}, the state obtained by processing its
prefix using the two-phase rules, a prefix agreeing with
its fixed collection $\CC$, and counters satisfying
\eqref{ii:budgets}. In phase~II its full-predictor family
is $\mathcal G_s$ and every full-predictor weight is positive.
An empty residual edge excludes a gap extension.
\end{lemma}
\begin{proof}
The residual-gap equivalence and reduced child formulas
are exactly those proved in Lemma~\ref{lem:residual}:
they do not use a prediction rule. For the state assertions,
induct on the invoked depth. At depth zero the original
families, state~\eqref{ii:initial-state}, empty prefix,
and zero counters satisfy the assertions.

Suppose they hold at $a$ and a child $ab$ is invoked.
The residual formulas give the correct child pair, and
$\UpdateTwo$ processes precisely the next bit from a
copy of the parent state. If that bit triggers the switch,
the first-phase updates are completed before initializing
the full pool indexed by $\mathcal G_b$; its weights are
one. Subsequently they are unchanged or multiplied by
the positive factors in~\eqref{ii:forecast}, so they
remain positive with the same family. The phase-I
components remain frozen after that initialization.

If two members of $\CC$ prescribe opposite bits at the
next variable, line~\ref{ii:line:conflict} returns before
any recursive invocation. Otherwise
line~\ref{ii:line:allowed} restricts the child to the
specified bit whenever there is one. Since $\CC$ already
agrees with $a$, it agrees with $ab$. The budget test
on line~\ref{ii:line:budget} guarantees all four upper
bounds for the child, and the updates preserve
nonnegativity. This proves the induction.
\end{proof}

\begin{lemma}[Covering the departures that are not recorded]
\label{ii:cover}
Suppose~\eqref{ii:guard} holds. If $a$ is a canonical
prefix with $\Complete_\star(a)$ failing, then $|a|<v$.
There is $\CC\subseteq\EE$, $|\CC|\le S_\star$, agreeing
with all of $a$ and specifying its assigned bit at every
rare phase-I departure and every confident phase-II
departure within $a$.
\end{lemma}
\begin{proof}
A complete feasible prefix has just one completion, its
gap support, so a failed test implies $|a|<v$.
Let $D_0,D_1$ be the sets of the indicated departure
coordinates assigned zero and one. They are disjoint.
Lemma~\ref{ii:lem:classification}(iii) bounds the rare
phase-I departures by $2k$. If a switch has occurred,
Lemma~\ref{ii:lem:phase2-counts} bounds confident
phase-II departures by $C_{\max}$; if not, there are
none. Thus $|D_0|+|D_1|\le2k+C_{\max}$.

Partition each nonempty $D_b$ into
$\lceil|D_b|/t_\star\rceil$ nonempty groups of size
at most $t_\star$. At this same failed prefix apply
Lemma~\ref{ii:grouping} to every group. Let $\CC$
be the set of resulting predictors after removing
duplicates. Each agrees with the whole prefix, and
each coordinate is specified correctly by its group's
predictor. Removing duplicates preserves these facts.
Moreover,
\[
 |\CC|\le\ceil{|D_0|/t_\star}+\ceil{|D_1|/t_\star}
 \le\ceil{(2k+C_{\max})/t_\star}+2=S_\star.
\]
If both sets are empty, take $\CC=\varnothing$.
\end{proof}
This collection is enumerated by
Algorithm~\ref{ii:alg:search} on line~\ref{ii:line:collections}.

\begin{lemma}[Reachability]\label{ii:reachability}
For $a,\CC$ as in Lemma~\ref{ii:cover}, the search for
that collection invokes the call with prefix $a$, unless
the overall algorithm returns a gap earlier.
\end{lemma}
\begin{proof}
Prove by induction on $r\in\{0,\ldots,|a|\}$ that the
first $r$ bits of $a$ are invoked unless a gap has
already been returned. The root is invoked when the
outer loop reaches $\CC$. Suppose its prefix
$p=(a_1,\ldots,a_r)$ is invoked and $r<|a|$.
Lemma~\ref{ii:invariants} gives the canonical state there.
Feasibility excludes an empty residual edge, and
$r<v$ excludes a complete prefix. If either child
completion test succeeds, a gap is returned, as required.
Assume both fail, and put $b=a_{r+1}$, $u=u_{r+1}$.

Agreement of $\CC$ with $a$ implies
$B_{\CC}(u)\subseteq\{b\}$, so no collection conflict
occurs. On a common phase-I or uncertain phase-II
step, the permitted set contains $b$: it is either
$\{b\}$ if specified by $\CC$, or $\{0,1\}$.
On either remaining type of step, if the canonical
bit is a departure, Lemma~\ref{ii:cover} ensures
$B_{\CC}(u)=\{b\}$, so $D=\{b\}$. If it is a
nondeparture, $b=\delta$; the collection either
specifies $b$ or the default preference supplies it.
In every case $b$ is allowed.

Updating this bit gives the canonical child state.
The common-step and common-departure budgets follow
from Lemma~\ref{ii:lem:classification}(ii); the phase-II
budgets follow from Lemma~\ref{ii:lem:phase2-counts},
or are zero before a switch. Thus the child passes
the budget test. If the other allowed bit is explored
first, its search terminates: depth strictly increases,
is at most $v$, and there are at most two recursive
children per call. It either returns a gap, or finishes
and the loop invokes $pb$. The copied state used for
that other child does not change the state for $pb$.
This proves the induction step.
\end{proof}

\begin{lemma}[Correctness]\label{ii:correctness}
Algorithm~\ref{ii:alg:search} terminates, returns
$\textnormal{\textsc{dual}}$ exactly on dual inputs,
and otherwise returns a distinguishing assignment.
\end{lemma}
\begin{proof}
Preprocessing is correct by Section~\ref{subsec:preprocessing}.
If the guard fails, exhaustive gap testing is correct
because preprocessing reduced the remaining question
to gap existence. Otherwise all enumerations are
finite and recursive depth is at most $v$, proving
termination. Every candidate returned after preprocessing
is checked against the original gap conditions, so
a dual input cannot yield a witness. Extending by zero
on inactive vertices preserves those conditions.

On a nondual input that passes preprocessing and the
guard, consider the canonical path. Its empty-prefix
completion test fails and its complete-prefix test
succeeds. Let $ab$ be the first canonical prefix
with a successful $\Complete_\star$ test. Then
$\Complete_\star(a)$ fails. Lemma~\ref{ii:cover}
supplies a collection for $a$, and
Lemma~\ref{ii:reachability} reaches its call unless
a gap is found earlier. Since $a$ is feasible and
incomplete, its child-completion loop tests
$\Complete_\star(ab)$ and returns a gap, unless
the other child test has already done so.

The successful child's bit need not agree with $\CC$,
which was constructed only for its failed parent.
Its updated state also need not satisfy the budgets.
The two completion tests precede the conflict test,
the choice of allowed recursive bits, and all child
state and budget tests. Thus those restrictions
cannot suppress the successful test. This is the
same ordering argument as in
Lemma~\ref{thm:search-correct}, with the new completion
limit and the newly proved reachability assertion.
\end{proof}

\section{Records and the improved running time}\label{ii:records}
\subsection{Deterministic reconstruction and counting}
For an actual invocation at prefix $a$, its record is
\begin{equation}\label{ii:record}
 \mathcal D=(\ell,\mathcal O,z,\CC),\qquad \ell=|a|,
\end{equation}
where $\mathcal O$ is the increasing list of common
phase-I indices at which the history departs, and
$z$ is the string of actual bits on uncertain phase-II
steps, in their processing order. These indices were
defined by the counter $j$ in Subsection~\ref{ii:phase1}.
The record fields satisfy
\begin{equation}\label{ii:record-bounds}
 \begin{split}
 &0\le\ell\le v,\qquad \mathcal O\subseteq[J_{\max}],
       \quad |\mathcal O|\le8B,\\
 &z\in\{0,1\}^{\le A_{\max}},\qquad
       \CC\subseteq\EE,\quad |\CC|\le S_\star.
 \end{split}
\end{equation}
Here $\{0,1\}^{\le A_{\max}}$ is the set of binary
strings of length at most $A_{\max}$.
These bounds hold on arbitrary invoked histories,
including infeasible ones, by the explicit budgets.

\begin{lemma}[Reconstruction]\label{ii:record-unique}
An actual call record determines its prefix, residuals,
and full two-phase state uniquely. Reconstruction
uses at most $v$ state updates and polynomial work
in $N$ per update; it need not enumerate completions.
\end{lemma}
\begin{proof}
Induct on the number $r$ of reconstructed bits,
starting with $\varepsilon,(\HH,\LL),\Sigma^\star_0$.
Suppose the first $r<\ell$ bits and their state are
known. That state and $u_{r+1}$ determine the phase,
preference, and classification before assigning the
next bit. They also determine $B_{\CC}(u_{r+1})$.
For an actual history it has no conflict at this point.

On a common phase-I step the next common index is
$j+1$. Set $b=1-\delta$ if $j+1\in\mathcal O$, and
$b=\delta$ otherwise. This is the actual bit by the
definition of $\mathcal O$. On an uncertain phase-II
step, take the next bit of $z$. On a rare phase-I or
confident phase-II step, take the collection's specified
bit if any, and otherwise take $\delta$; this is the
only recursive bit allowed on such a step. Applying
$\UpdateTwo$ and the residual child formulas gives
the uniquely determined next state and residuals.
This proves the induction, including the switch time,
switch sign, and phase-II initialization.

For an actual record the prescribed bits satisfy
collection consistency and the budgets at each
invoked child. In particular, every entry of
$\mathcal O$ and every bit of $z$ has been consumed
after $\ell$ transitions. Ancestor completion tests
must all have failed, so omitting them does not change
the reconstructed actual history. An empty residual
edge is allowed at the final depth, since that call
can terminate immediately. Polynomial arithmetic
cost is proved in Lemma~\ref{ii:arithmetic}.
\end{proof}

\begin{lemma}[Description length and number of calls]
\label{ii:call-count}
Over all collections, all actual invocations have
distinct records. Their maximum binary description
length and the logarithm of their total number are
\[
 O\!\left(B(t_\star+\log B)+A_{\max}+BS_\star+B\right)
 =O\!\left(\frac{B^{3/2}}{\sqrt{\log(B+1)}}\right).
\]
\end{lemma}
\begin{proof}
Encode $\ell$ in $\lceil\log(v+1)\rceil$ bits, then
$|\mathcal O|$ in $\lceil\log(8B+1)\rceil$ bits,
followed by its indices in
$\lceil\log(J_{\max}+1)\rceil$ bits each.
Next encode $|z|$ in $\lceil\log(A_{\max}+1)\rceil$
bits and append its literal bits. Finally encode
$|\CC|$ in $\lceil\log(S_\star+1)\rceil$ bits,
followed by its increasing predictor indices in $B$
bits each. The lengths make all fields unambiguous.
The maximum encoded length is
\begin{align}
 L_{\max}={}&\ceil{\log(v+1)}+\ceil{\log(8B+1)}
       +8B\ceil{\log(J_{\max}+1)}\nonumber\\
 &+\ceil{\log(A_{\max}+1)}+A_{\max}
       +\ceil{\log(S_\star+1)}+BS_\star.\label{ii:length}
\end{align}
Since $Q=2^{t_\star}$,
$\log(J_{\max}+1)=O(t_\star+\log B)$.
Lemma~\ref{lem:predictor-size} bounds the depth field
by $O(B)$. Also $A_{\max}=O(B^{6/5})$, so its
length field has $O(\log B)$ bits, and
$S_\star=O(B)$, so the final length field does too.
This gives the first displayed estimate.

For the second, the parameter bounds proved in
Lemma~\ref{ii:lem:guard} give
\[
 t_\star=\Theta(\sqrt{B/\lambda}),\qquad
 k,C_{\max}=O(B/\lambda),\qquad
 S_\star=O\!\left(1+\frac{B}{\lambda t_\star}\right).
\]
Thus $BS_\star=O(B+B^2/(\lambda t_\star))=O(Bt_\star)$.
Moreover $\log B=O(t_\star)$ and
$B^{6/5}=O(Bt_\star)$: their respective ratios to
$t_\star$ and $Bt_\star$ are bounded because fixed
powers of $\log B$ grow more slowly than positive
powers of $B$. These estimates hold as $B\to\infty$;
enlarging their constants covers the finitely many
integers $B\ge2$ below that range. Consequently
$L_{\max}=O(Bt_\star)=O(B^{3/2}/\sqrt{\log(B+1)})$.

By Lemma~\ref{ii:record-unique}, equal records give
the same prefix and collection. Within a fixed search,
each prefix has just one possible parent; each child
bit is tried once by that parent. Induction from the
single root therefore shows that a prefix is invoked
at most once. Each collection is enumerated once, so
equal records identify the same invocation. There
are fewer than $2^{L_{\max}+1}$ binary strings of
length at most $L_{\max}$, proving the call bound.
No feasibility assumption is used in this count.
\end{proof}

\subsection{Exact arithmetic and total time}
\begin{lemma}[Exact polynomial transition cost]\label{ii:arithmetic}
On arbitrary processed histories of length at most
$v$, every state update, preference and classification
computation, collection check, and residual-child
construction can be carried out with $N^{O(1)}$ bit
operations. The same holds for an individual
$\Complete_\star$ candidate and for generating the
next edge selection or predictor collection.
\end{lemma}
\begin{proof}
Phase-I voting arithmetic is precisely that of
Lemma~\ref{lem:transition-time}. Every classification
weight is zero or $Q^h$ with $0\le h\le v$; hence
it has at most $vt_\star+1$ bits. The sums $W,w$
and comparison $Q^2w\le W$ use
$O(vt_\star+B+t_\star)$ bits. Updates are deletion,
retention, or multiplication by the power of two
$Q$. The sentinel stays one. These are polynomial
operations without any canonical-path assumption.

For phase~II, write $q=A+C\le v$ for the number of
updates so far. Represent $z_e=a_e/2^{b_0q}$.
Initially $a_e=1$. Each update multiplies $a_e$
by $2^{b_0}-1$ for a correct label or by one for
an incorrect label, while multiplying the common
denominator by $2^{b_0}$. Thus
$1\le a_e\le2^{b_0v}$ and every numerator has
$O(b_0v+1)$ bits. Put $Z=\sum_e a_e$ and
\[
 F_b=\sum_e a_e\begin{cases}
          2^{b_0}-1,&f_e(u)=b,\\1,&f_e(u)\ne b.
          \end{cases}
\]
Then $p(b)=F_b/(2^{b_0}Z)$. The uncertain-round
test is exactly the two integer comparisons
$2^{g_0}F_b\ge2^{b_0}Z$, for $b=0,1$;
the confident preference is obtained by comparing
$F_0,F_1$. All integers have $O(b_0v+B+g_0)$
bits. Since there are at most $R\le N$ experts
and $t_\star,b_0,g_0\le B=O(\log N)$, binary
addition and multiplication take polynomial time.
For example, using schoolbook multiplication and
the looser bounds $B,v,R\le N$, all these
operations, copies, and scans fit within $O(N^6)$
bit operations per transition.

All counters have polynomial bit length; even an
arbitrary processed history increments each at
most $v$ times. Residuals, candidates, and selection
successors have the implementations in
Lemma~\ref{lem:transition-time}, with
$t_\star\le B$ in place of $t$. This proves the
remaining assertions. No floating-point arithmetic
or approximate comparison is used.
\end{proof}

\begin{lemma}[Total running time]\label{ii:running-time}
Algorithm~\ref{ii:alg:search} satisfies the bit-operation
bound of Theorem~\ref{thm:main}.
\end{lemma}
\begin{proof}
Preprocessing and construction of the shared objects
have polynomial cost by Section~\ref{sec:complexity}. All new
parameters and the rational guard can be computed
in polynomial time. For example, $t_\star$ is the
least integer with $\lambda t_\star^2\ge B$;
the other ceilings use integer division and all
dyadic fractions use their stated integer exponents.
If the guard fails, Lemma~\ref{ii:lem:guard} bounds
$v$ by an absolute constant. Exhaustive testing
therefore has polynomial cost in the original
input size, even if it has many inactive vertices.

Assume the guard holds. As in the proof of
Lemma~\ref{lem:running-time}, a completion call
tests at most $2(t_\star+1)2^{Bt_\star}$ candidates,
since each input family has fewer than $2^B$
edges. Lemma~\ref{ii:arithmetic} bounds its cost
by $2^{O(Bt_\star)}N^{O(1)}$. Each invocation
has at most two such tests and at most two other
transitions. Lemma~\ref{ii:call-count} bounds
the total number of calls, including all outer
roots, by $2^{O(Bt_\star)}$. This also pays for
enumerating collections and initializing their
states, each in polynomial time. Thus
\begin{equation}\label{ii:timeB}
 T\le2^{O(B^{3/2}/\sqrt{\log(B+1)})}N^{O(1)}.
\end{equation}

The function $x^{3/2}/\sqrt{\log(x+1)}$ is
increasing for $x\ge1$. Indeed, the derivative
of its natural logarithm is
$3/(2x)-1/[2(x+1)\ln(x+1)]>0$, using
$\ln(x+1)\ge x/(x+1)$.
Consequently $B=O(\log\mu)$ from
Lemma~\ref{lem:predictor-size} bounds the
exponential factor in~\eqref{ii:timeB} by
$2^{O(\Phi_2(\mu))}$. Also
$N\le(n+1)\mu$ as in Lemma~\ref{lem:running-time},
and $\mu^{O(1)}$ is absorbed by that exponential.
This proves the claimed separation of $\mu$ and $n$.
The estimate $B=O(\log N)$ and absorption of
$N^{O(1)}$ similarly give $2^{O(\Phi_2(N))}$.
The bounded cases are included by the definition
\eqref{ii:scale} and a larger absolute constant.
\end{proof}
The time and witness assertions of Theorem~\ref{thm:main}
follow from Lemmas~\ref{ii:correctness} and~\ref{ii:running-time}.
The next two sections prove its storage and certificate assertions.

\begin{remark}[Role of classification in the stronger bound]
Classification is unnecessary for the bound in
the one-phase algorithm, but the stronger proof
uses it twice. Its bound $d=O(B/t_\star)$ makes
the comparison error $d/k$ small at the switch;
the voting pool alone would give only $B/k$,
which need not be small. It also bounds the
common-step indices, so their departure locations
cost $O(B(t_\star+\log B))$ bits instead of
requiring all departures to be covered. These
are requirements of this proof, not a lower
bound ruling out a different proof without
classification. No practical speed improvement
is claimed for the parameter choices above.
\end{remark}

\section{Polynomial-space implementation}\label{sec:space}
Working storage counts mutable storage beyond the read-only
input; the verifier's certificate may also be read-only.
We count the maximum bits used simultaneously, rather than
the sum used by successive calls, and include all stored
copies of input tables and an output buffer in the bounds
below. A \emph{recursive frame}
contains the prefix, residual pair, prediction state, and
loop position retained for one invocation of $\ExploreTwo$.
Original edges, predictor identities, numerical parameters,
and the current collection are shared by all frames.

\begin{lemma}[Working-storage bounds]\label{lem:space}
The two-phase algorithm has an exact implementation with
the following bounds, on arbitrary explored histories.
\begin{enumerate}[label=(\roman*)]
\item Shared tables and enumeration data use
$O(N\log(N+2)+Rv)$ bits. Beyond those data and its input
prefix, $\Complete_\star$ uses
$O(v+t_\star\log(N+2))$ bits.
\item One recursive frame, together with temporary state
copies, arithmetic buffers, and residual-child construction,
uses $O(N^2\log(N+2))$ bits.
\item Depth-first execution of $\SearchTwo$ uses
$O(N^3\log(N+2))$ working bits.
\item The verifier in Section~\ref{sec:limited} uses
$O(N^2\log(N+2))$ working bits.
\end{enumerate}
\end{lemma}
\begin{proof}
We give storage bounds for the actual representations used
in Lemma~\ref{ii:arithmetic} and for the corresponding
enumeration and recursive steps.

\paragraph{Polynomial-space implementation: shared tables and preprocessing.}
At line~\ref{ii:line:preprocess} of
Algorithm~\ref{ii:alg:search}, store incidence lists with
binary vertex and edge indices, one deletion flag per
edge, and the dictionary between active indices and
original vertex indices. These use
$O(N\log(N+2))$ bits. Pairwise containment and intersection
tests reuse their scan indices and Boolean flags; a table
of all pairwise answers is unnecessary. The endpoint and
edge-size tests use an additional $n$-bit support buffer
and $O(\log(N+2))$-bit indices and counters, within the
same bound. The returned assignment has at most $n\le N$
bits and fits in that buffer.

At line~\ref{ii:line:parameters}, represent a partial
predictor by a length-$v$ vector over $\{0,1,*\}$,
using two bits per entry. Generate triples in the fixed
order and compare each induced vector with the retained
ones before adding a new identity. There are $R$ retained
vectors, so this table uses $O(Rv)$ bits. Representative
triple indices add $O(R\log(N+2))$ bits. Storing original
edges also as incidence vectors uses
$O((|\HH|+|\LL|)v)=O(Rv)$ further bits. These tables are
shared; recursive calls do not copy them.

\paragraph{Polynomial-space implementation: enumerations and completion tests.}
The assignment loop on line~\ref{ii:line:brute} stores one
$v$-bit counter and one support at a time. At
line~\ref{ii:line:collections}, a collection is represented
by its increasing list of predictor indices and its length.
It uses $O(S_\star B+\log(S_\star+1))$ bits. The definitions
give $k\le B$, $C_{\max}\le2B$, and $t_\star\ge1$,
so $S_\star\le4B+2$. Consequently this storage is
$O(B^2)$, absorbed by $O(N\log(N+2))$.

In Algorithm~\ref{alg:complete}, instantiated with
$t_\star$, the selection loops on
lines~\ref{line:upper-selection} and~\ref{line:lower-selection}
retain one increasing list of at most $t_\star$ edge
indices, of size $O(t_\star\log(N+2))$ bits. Construct
its union in a $v$-bit buffer and its candidate in a second
such buffer at line~\ref{line:upper-candidate} or
\ref{line:lower-candidate}. The gap tests on
lines~\ref{line:upper-check} and~\ref{line:lower-check}
scan the original edges, reusing their indices and flags.
The buffers are reused for the next selection. Thus the
completion routine never retains its entire enumeration.
This proves (i).

\paragraph{Polynomial-space implementation: exact prediction states.}
For phase-I voting weights, Lemma~\ref{lem:transition-time}
uses a common denominator $2^D$, where $D\le v$ counts
phase-I departures. Here $D=M_c+n_0+n_1$, so the shared
exponent is determined by the stored counters.
Each numerator has $O(v+B)$ bits,
so the array and voting sums require $O(K(v+B))$ bits.
The common denominator can be stored by its exponent or
as a binary integer; either fits within this bound.
The phase-I update on line~\ref{ii:line:phase1-updates}
uses only the constant numerator multipliers described
in that lemma.

Each classification weight is zero or $Q^h$ with
$0\le h\le v$, hence uses $O(vt_\star+1)$ bits.
Its array and the sums $W,w$ require
$O(R(vt_\star+B))$ bits. The comparison $Q^2w\le W$
adds at most $2t_\star$ bits to a working integer.
Multiplication by $Q=2^{t_\star}$ is an exact binary
shift. The sentinel is represented by the constant one.
These bounds hold even when the prefix is infeasible;
the sharper canonical-path bound on $W$ is not used.

At line~\ref{ii:line:switch} the full-predictor array is
initialized with numerators one. After $q\le v$ phase-II
updates, use the denominator $2^{b_0q}$ and the positive
numerators of Lemma~\ref{ii:arithmetic}. Each numerator
has $O(vb_0+1)$ bits. There are at most $R$ indices,
so the array, its denominator, and the mixture sums use
$O(R(vb_0+B))$ bits. Comparing the mixture fractions
with $\gamma$ adds at most $g_0$ bits by the exact
cross-multiplication in that lemma. The update on
line~\ref{ii:line:phase2-update} multiplies a numerator
by one or $2^{b_0}-1$. Each label is read from its
original edge; no family of completed assignments is
stored. Frozen phase-I components are retained within
the same bounds.

Counters of processed steps are at most $v$, and phase
and sign flags use constant space. Parameters and caps
are stored in binary. For example, $Q$ uses
$t_\star+1$ bits and $J_{\max}=20B2^{2t_\star}$ uses
$O(t_\star+\log B)$ bits; there is no array indexed
by all $J_{\max}$ possible ordinals. Ordinary integer
arithmetic needs only a constant number of buffers of
the operand and result lengths. The polynomial-time
implementation is already proved in
Lemma~\ref{ii:arithmetic}.

\paragraph{Polynomial-space implementation: residuals, frames, and the stack.}
Each original edge yields at most one edge before each
residual reduction. Hence the two residual families
together have at most $2R$ edges, and their incidence
vectors use $O(Rv)$ bits. At
line~\ref{ii:line:child-pair}, delete the next variable
or retain avoiding edges, then reduce by pairwise
containment scans with deletion flags. These buffers,
flags, and indices use $O(Rv+R+\log(N+2))$ bits.

A frame also retains at most $v$ assigned bits, the
state just bounded, and a position in the loop over
the at most two elements of $D$. The state copy at
line~\ref{ii:line:copy}, the child residuals, and
temporary arithmetic buffers change storage by only
a constant factor. Thus one frame and these temporaries
use
\[
 O\!\left(Rv+K(v+B)+R(vt_\star+B)
                 +R(vb_0+B)+v+B+\log(N+2)\right)
 =O(N^2\log(N+2)),
\]
using $R,K,v\le N$ and
$t_\star,b_0,g_0\le B=O(\log(N+2))$. This proves (ii).
The analysis records $\mathcal O,z$ are not needed by
the deterministic search and are not stored in its frames.

On line~\ref{ii:line:recursive-call}, retain the parent
while exploring one child, discard the child's frame
on return, and then process the next allowed bit.
At most $v+1$ frames coexist, because every invocation
increases prefix length. The two completion tests on
line~\ref{ii:line:completions} finish before a recursive
child is invoked, so one set of completion buffers can
be shared throughout execution. The collection loop
waits for its current root search to finish before
advancing to the next collection. Including shared
tables and an output buffer, the peak working storage is
\begin{equation}\label{eq:unified-space}
 O\!\left(N\log(N+2)+Rv+(v+1)N^2\log(N+2)
                  +v+t_\star\log(N+2)\right)
 =O(N^3\log(N+2)).
\end{equation}
This proves (iii), including the smaller exhaustive-search
branch.
The same upper bound covers the one-phase algorithm:
its selection limit also satisfies $t\le B$, its state
needs only the voting array and departure counter, and
its recursion has no greater depth.

\paragraph{Polynomial-space implementation: the verifier.}
The verifier of Section~\ref{sec:limited} reconstructs
at most one current prefix, residual pair, and state.
It overwrites that state after each step; it has no
recursive search stack. Its bounded record and nominated
selection use $O(Bt_\star)$ bits in the guard-holds case,
by~\eqref{ii:length} and Lemma~\ref{ii:call-count}.
The guard-failure support uses $v$ bits. Parsing, state
updates, and the single candidate check use the shared
tables and at most a constant number of frame-sized
buffers. These fit within $O(N^2\log(N+2))$ bits,
proving (iv). The detailed parsing and replay rules
below also show that this bound applies to malformed
records; their stated lengths are checked before the
corresponding data are processed.
\end{proof}

\section{Limited nondeterminism from the two-phase algorithm}
\label{sec:limited}
A guessed bit is a nondeterministic binary choice.
We write $\mathrm{GC}(f(N),\mathrm{PTIME})$ for the class
of problems accepted by a deterministic polynomial-time
verifier supplied with at most $O(f(N))$ guessed bits.
The polynomial running time is measured in the explicit
input size $N$. The result below also separates the
certificate length from the number of input variables:
its bound uses $\mu$, not $n$.

\begin{proposition}[Short nonduality certificates]
\label{prop:certificates}
For the reduced inputs of Theorem~\ref{thm:main}, there
is a deterministic verifier such that every nondual input
has an accepted certificate of $O(\Phi_2(\mu))$ bits and
no dual input has an accepted certificate. The verifier
runs in polynomial time in $N$, uses
$O(N^2\log(N+2))$ working bits, and reconstructs a
distinguishing assignment whenever it accepts.
\end{proposition}
\begin{proof}
The input determines which of the following three cases
applies, so a certificate needs no separate tag for them.
The verifier first performs the deterministic preprocessing
of Section~\ref{subsec:preprocessing}.

\paragraph{Inputs decided by preprocessing.}
If preprocessing returns $\textnormal{\textsc{dual}}$,
reject every certificate. If it returns a witness, accept
only the empty certificate and only after checking the
discrepancy~\eqref{eq:witness} directly on the original
edge lists. This handles all endpoint, disjoint-edge,
and edge-size witnesses with zero guessed bits and
polynomial verification time.

\paragraph{Guard failure.}
Otherwise form the active universe, predictor indexing,
and two-phase parameters, and test~\eqref{ii:guard}.
If it fails, the certificate is exactly a $v$-bit
incidence vector for $X\subseteq U$. Accept exactly
when $X$ satisfies~\eqref{eq:gap}. By
Lemma~\ref{ii:lem:guard}, $v$ is bounded by an absolute
constant on this branch. The verifier checks only the
nominated support; it does not enumerate assignments.

\paragraph{Certificates when the guard holds.}
In this case the certificate consists of a record
$\mathcal D=(\ell,\mathcal O,z,\CC)$ encoded as in
\eqref{ii:length}, followed by a child bit $b$, a
one-bit completion type $\sigma\in\{+,-\}$, and a
selection of original edges. The depth must satisfy
$0\le\ell\le v-1$; the other record fields satisfy
\eqref{ii:record-bounds}. For type $+$ the selected
family belongs to $\HH$, and for type $-$ it belongs
to $\LL$. Its cardinality $r\le t_\star$ is encoded
in $\lceil\log(t_\star+1)\rceil$ bits, followed by
its increasing edge indices in $B$ bits each.
This width suffices because both family sizes are
at most $R<2^B$.

Before processing entries, check all encoded lengths,
caps, index ranges, and strict increases of the three
index lists. Reject
malformed strings, missing bits, or trailing data.
A computable total length cap is
\begin{equation}\label{eq:certificate-cap}
 L_{\max}+2+\ceil{\log(t_\star+1)}+t_\star B,
\end{equation}
where $L_{\max}$ is given in~\eqref{ii:length}.
Reject a longer string after inspecting at most this
cap plus one bits; an oversized string need not be
read in full. The corresponding caps in the other
two cases are zero and $v$.

\paragraph{Reconstructing the nominated parent.}
Start from $a=\varepsilon$, residuals $(\HH,\LL)$,
and $\Sigma^\star_0$. For exactly $\ell$ coordinates,
compute the current phase, preference $\delta$,
classification, and $B_{\CC}(u)$ from the reconstructed
state, as in Algorithm~\ref{ii:alg:explore}. Reject
an empty residual edge or a collection conflict.
On a common phase-I step, its index is $j+1$:
take $1-\delta$ when this index is in $\mathcal O$,
and $\delta$ otherwise. An entry of $\mathcal O$ is
consumed when that indexed common step is processed.
On an uncertain phase-II
step take the next unconsumed bit of $z$, rejecting
if none remains. On a rare phase-I or confident
phase-II step take the bit specified by $\CC$ if
there is one, and otherwise take $\delta$.

In every case reject if the chosen bit contradicts
any specification in $\CC$. Apply $\UpdateTwo$,
reject a violation of~\eqref{ii:budgets}, and form
the residual child by~\eqref{eq:child0}--\eqref{eq:child1}.
Advance the prefix by this bit. After $\ell$ such
steps reject an empty residual edge or any unused
entry of $\mathcal O$ or unused bit of $z$.
These are deterministic replay rules, with no further
guessed choices. They are the bit-reconstruction rules
of Lemma~\ref{ii:record-unique}; they can also be
applied to a proposed record that is not an actual
invocation, rejecting it if a stated check fails.

No earlier completion test is performed during replay.
In particular, acceptance does not assert that this
record would actually be reached before the deterministic
search returned some other witness. The final direct
gap check supplies soundness independently of that issue.

\paragraph{Checking the nominated completion.}
Let $a$ be the reconstructed parent. Append the
certificate's bit $b$ and construct just the nominated
candidate at $ab$, using~\eqref{eq:upper} for $\sigma=+$
or~\eqref{eq:lower} for $\sigma=-$ and its selected
family. Accept exactly when this candidate satisfies
both gap conditions~\eqref{eq:gap} on the original
families. The bit $b$ is not checked against $\CC$,
and its prediction-state update and budget test are
not performed. This matches the child-completion
loop on line~\ref{ii:line:completions}, which precedes
those restrictions. Testing consistency at this final
bit could wrongly reject the successful completion
used in the correctness proof.

\paragraph{Soundness.}
The preprocessing case explicitly verifies a discrepancy
in~\eqref{eq:witness}. In the other cases acceptance
explicitly verifies a gap. Preprocessing has established
the intersection condition, so a gap is a nonduality
witness. Restoring original vertex names and assigning
zero outside $U$ preserves both tests. Consequently
no certificate is accepted on a dual input, even if
a proposed history is noncanonical or does not
correspond to an actual search invocation.

\paragraph{Completeness.}
A nondual input decided by preprocessing has the
empty accepted certificate. If preprocessing passes
and the guard fails, a gap exists and its $v$-bit
support is accepted. Otherwise choose the first
successful completion along the two-phase canonical
path as in Lemma~\ref{ii:correctness}. Write its
prefix as $ab$, so $\Complete_\star(a)$ fails and
$|a|\le v-1$. Choose $\CC$ by Lemma~\ref{ii:cover},
and record $\ell=|a|$, its common phase-I departure
indices, and its uncertain phase-II bits. Nominate
the successful child's bit, completion type, and
edge selection.

Induction shows that replay recovers the canonical
prefix $a$. At a common or uncertain step the
corresponding record entry gives exactly the actual
bit. At any other departure the covering collection
specifies that bit; at a nondeparture it either
specifies the same bit or leaves the default preference.
Every member of $\CC$ agrees with $a$, so all
consistency checks pass. The classification and
phase-II count lemmas give the required budgets,
and feasibility excludes empty residual edges.
The state update is deterministic, completing the
induction. All recorded entries have been consumed
at the end. The nominated candidate is the successful
gap, so the verifier accepts. This argument is
independent of whether the outer search would have
returned an earlier witness for another collection.

\paragraph{Length and polynomial verification time.}
By Lemma~\ref{ii:call-count}, the record cap is
$O(Bt_\star)$. The additional fields in
\eqref{eq:certificate-cap} also have $O(Bt_\star)$
bits. Hence the certificate length on this branch is
\[
 O(Bt_\star)
 =O\!\left(\frac{B^{3/2}}{\sqrt{\log(B+1)}}\right)
 =O(\Phi_2(\mu)),
\]
using $B=O(\log\mu)$ and the monotonicity calculation
in Lemma~\ref{ii:running-time}. Guard-failure certificates
have absolutely bounded length, also $O(\Phi_2(\mu))$
because $\Phi_2(\mu)\ge1$ for $\mu\ge2$.
Preprocessing certificates have zero length.

All parsing caps are polynomially bounded in $N$.
For example $t_\star,b_0,g_0\le B$ and
$2^B\le2N$ imply polynomial bounds for $J_{\max}$
and $A_{\max}$, while $S_\star\le4B+2$.
Thus even header and length rejection takes polynomial
time. Replay has at most $v$ transitions, each of
polynomial bit complexity by Lemma~\ref{ii:arithmetic}.
Forming and checking one nominated candidate is also
polynomial. No enumeration over alternative collections,
edge selections, or search branches is performed.
Lemma~\ref{lem:space}(iv) supplies its working-storage
bound. Every accepting branch constructs the checked
support and hence a distinguishing assignment.
\end{proof}

\begin{corollary}[Limited nondeterminism]\label{cor:limited}
Nonduality belongs to
$\mathrm{GC}(\Phi_2(N),\mathrm{PTIME})$.
Equivalently, duality has a co-nondeterministic
polynomial-time decision procedure with
$O(\Phi_2(N))$ guessed bits. More precisely, the
nonduality verifier needs only $O(\Phi_2(\mu))$
guessed bits on the given input.
\end{corollary}
\begin{proof}
Guess a certificate of the length bounded in
Proposition~\ref{prop:certificates} and run its
deterministic verifier. Soundness and completeness
give exactly nonduality. The function $\Phi_2$ is
nondecreasing: writing $L=\log x\ge1$, it is
$L^{3/2}$ for $1\le L\le2$, and for $L\ge2$
the natural logarithm of $L^{3/2}/\sqrt{\log L}$
has positive derivative
$3/(2L)-1/(2L\ln L)$. The expressions agree at $L=2$.
Since $\mu\le N$, the length is therefore also
$O(\Phi_2(N))$. Taking the complementary decision
condition gives the stated duality procedure.
\end{proof}

\begin{proof}[Proof of Theorem~\ref{thm:main}]
Lemma~\ref{ii:correctness} gives the decision and
witness guarantees, and Lemma~\ref{ii:running-time}
gives the running-time bound. Lemma~\ref{lem:space}(iii)
proves the algorithm's working-storage bound.
Proposition~\ref{prop:certificates} gives the certificate
length, deterministic polynomial verification time,
verifier storage, and reconstruction of a distinguishing
assignment. These statements cover the preprocessing,
guard-failure, and recursive cases.
\end{proof}

\paragraph{Disclosure of AI assistance.}

The initial algorithmic idea emerged via ChatGPT (Astra 6.2). The authors developed the full algorithm, mathematical details, and analysis, and take full responsibility for the manuscript's content.
\bibliographystyle{plain}
\bibliography{monotone-duality-references}

@article{FK96,
  author  = {Fredman, Michael L. and Khachiyan, Leonid},
  title   = {On the complexity of dualization of monotone disjunctive normal forms},
  journal = {Journal of Algorithms},
  volume  = {21},
  number  = {3},
  pages   = {618--628},
  year    = {1996},
  doi     = {10.1006/jagm.1996.0062}
}

@misc{KKW26,
  author       = {Kobayashi, Yasuaki and Kurita, Kazuhiro and Wasa, Kunihiro},
  title        = {An {ETH}-based quasipolynomial lower bound for {Dualization}},
  year         = {2026},
  howpublished = {arXiv:2610.11473v2},
  eprint       = {2610.11473},
  archivePrefix = {arXiv},
  primaryClass = {cs.DS},
  url          = {https://arxiv.org/abs/2610.11473v2}
}

@misc{Elb26,
  author       = {Elbassioni, Khaled},
  title        = {Unconditional lower bounds for the {Fredman--Khachiyan} algorithms for monotone {Boolean} duality testing},
  year         = {2026},
  howpublished = {arXiv:2610.34474},
  eprint       = {2610.34474},
  archivePrefix = {arXiv},
  primaryClass = {cs.CC},
  url          = {https://arxiv.org/abs/2610.34474}
}

@misc{SH26,
  author       = {{MIT Hardness Group} and Brunner, Josh and Demaine, Erik D. and Frei, Fabian and Gomez, Timothy and Hecher, Markus and Li, Jeffery and Lynch, Jayson},
  title        = {{ETH} is dead, long live {SH}},
  year         = {2026},
  howpublished = {arXiv:2611.02650v2},
  eprint       = {2611.02650},
  archivePrefix = {arXiv},
  primaryClass = {cs.CC},
  url          = {https://arxiv.org/abs/2611.02650v2}
}

@article{AHK12,
  author  = {Arora, Sanjeev and Hazan, Elad and Kale, Satyen},
  title   = {The Multiplicative Weights Update Method: a Meta-Algorithm and Applications},
  journal = {Theory of Computing},
  volume  = {8},
  number  = {6},
  pages   = {121--164},
  year    = {2012},
  doi     = {10.4086/toc.2012.v008a006}
}
\appendix
\section{A worked-out example of the prediction and weight updates}
\label{app:weight-example}

This appendix illustrates the phase-I voting and classification
rules of the two-phase algorithm. We evaluate these rules
along a prescribed history; for this small instance the
numerical guard fails, so the actual overall algorithm
uses its exhaustive-search branch rather than the recursion.

Let $U=\{1,2,3,4,5\}$, with the variables processed in
this order, and consider
\[
\begin{aligned}
\HH&=\{E_1=\{2,3\},\ E_2=\{2,4\},\ E_3=\{1,3,5\}\},\\
\LL&=\{T_1=\{1,2,4\},\ T_2=\{2,5\},\ T_3=\{3,4,5\}\}.
\end{aligned}
\]
Both hypergraphs are reduced, and every $\HH$-edge
intersects every $\LL$-edge.

We illustrate the prediction and update rules along
the assigned prefix
\[
a=00,
\]
which assigns zero to variables $1$ and $2$.
This prefix is feasible: $X=\{3,4\}$ meets every
$\HH$-edge and contains no $\LL$-edge.

There are seven partial predictors generated by $\HH$
and eight generated by $\LL$. Their six domains are
distinct, and predictors generated from different pivots of the same edge are distinct. Thus no duplicates occur,
and
\[
\begin{aligned}
R&=15,\qquad K=17,\qquad B=\ceil{\log_2 17}=5,\\
\lambda&=\ceil{\log(B+1)}=3,\qquad
t_\star=\ceil{\sqrt{B/\lambda}}=2,\qquad Q=2^{t_\star}=4.
\end{aligned}
\]
Here $k=2$, $d=23$, $b_0=g_0=1$, and
$\beta=\gamma=1/2$. Thus $h_0=13>\gamma/2=1/4$,
confirming failure of~\eqref{ii:guard}.
For the local recursion illustration take $\CC=\varnothing$;
both bits are then allowed at the common steps below.
Initially, every voting weight $\omega_e$ and every
classification weight $c_\rho$ equals one.
The classification sentinel also has weight one.

Recall that, on a departure assigning zero, a partial
predictor's voting weight is updated by
\[
\omega'_\rho=
\begin{cases}
2\omega_\rho,&\rho\text{ specifies zero at the current variable},\\
0,&\rho\text{ specifies one at the current variable},\\
\omega_\rho,&\rho\text{ leaves the current variable unspecified}.
\end{cases}
\]
The corresponding multipliers for the biased predictors
$e_+$ and $e_-$ are $1/2$ and $3/2$, respectively.
On a common step, a classification weight is set to zero
if its predictor contradicts the assigned bit and is
retained otherwise.

\subsection{The empty prefix}

At $a=\varepsilon$, the next variable is $1$.
Three partial predictors specify zero there, namely $p_{E_3,3}$, $p_{E_3,5}$, $q_{T_1,1}$, three
specify one, namely $p_{E_3,1}$,$q_{T_1,2}$, $q_{T_1,4}$, and the remaining nine partial predictors leave variable $1$
unspecified.
Consequently,
\[
V_0
=3+\frac92+\frac14+\frac34
=\frac{17}{2},
\qquad
V_1
=3+\frac92+\frac34+\frac14
=\frac{17}{2}.
\]
The tie rule therefore gives preference $\delta=1$.

The classification pool has total weight
\[
W=1+\sum_{\rho\in\EE}c_\rho=16,
\]
including the sentinel. The total classification weight
specifying the opposite value, zero, is $w=3$.
Since
\[
Q^2w=16\cdot3=48>16=W,
\]
the step is common.

We assign zero to variable $1$, so this step is a
departure. The predictors specifying zero at variable $1$
have their voting weights doubled, while those specifying
one have their voting weights set to zero. Predictors
leaving variable $1$ unspecified retain their voting
weights. The biased weights become
\[
\omega_{e_+}=\frac12,
\qquad
\omega_{e_-}=\frac32.
\]
In the classification pool, the three predictors
specifying one at variable $1$ are deleted; the other
classification weights remain one.

\subsection{The prefix $a=0$}

The next variable is $2$. Among the partial predictors,
the total voting weight specifying zero is $3$,
the total specifying one is $5$, and the total leaving
variable $2$ unspecified is $7$:
\[
\begin{array}{c|cccc}
\rho
& p_{E_1,3} & p_{E_2,4} & q_{T_1,2} & q_{T_2,2}\\ \hline
\rho(2) & 0 & 0 & 0 & 0\\
\omega_\rho & 1 & 1 & 0 & 1
\end{array}
\qquad
\text{Total weight: }3.
\]

\[
\begin{array}{c|ccccc}
\rho
& p_{E_1,2} & p_{E_2,2} & q_{T_1,1}
& q_{T_1,4} & q_{T_2,5}\\ \hline
\rho(2) & 1 & 1 & 1 & 1 & 1\\
\omega_\rho & 1 & 1 & 2 & 0 & 1
\end{array}
\qquad
\text{Total weight: }5.
\]

\[
\begin{array}{c|cccccc}
\rho
& p_{E_3,1} & p_{E_3,3} & p_{E_3,5}
& q_{T_3,3} & q_{T_3,4} & q_{T_3,5}\\ \hline
2\in\dom(\rho)?
& \text{no} & \text{no} & \text{no}
& \text{no} & \text{no} & \text{no}\\
\omega_\rho & 0 & 2 & 2 & 1 & 1 & 1
\end{array}
\]
The last group contributes
$7/2$ to each weighted vote.
Hence
\[
\begin{aligned}
V_0
&=3+\frac72
  +\frac12\cdot\frac14
  +\frac32\cdot\frac34
 =\frac{31}{4},\\
V_1
&=5+\frac72
  +\frac12\cdot\frac34
  +\frac32\cdot\frac14
 =\frac{37}{4}.
\end{aligned}
\]
Thus the preference is again $\delta=1$.

There are twelve remaining classification weights equal
to one, so $W=13$, including the sentinel.
Three of these predictors specify zero at variable $2$,
namely $p_{E_1,3}$, $p_{E_2,4}$, and $q_{T_2,2}$,
giving $w=3$. Therefore
\[
Q^2w=48>13=W,
\]
and this step is also common.

We assign zero to variable $2$, giving another departure.
The voting weights of $p_{E_1,3}$, $p_{E_2,4}$, and
$q_{T_2,2}$ are doubled from one to two, while those of
$p_{E_1,2}$, $p_{E_2,2}$, $q_{T_1,1}$, and $q_{T_2,5}$
are set to zero. All other partial predictors retain
their previous voting weights. The biased weights become
\[
\omega_{e_+}=\frac14,
\qquad
\omega_{e_-}=\frac94.
\]
The classification update deletes four additional
predictors that specify one at variable $2$.
Eight partial predictors retain classification weight one.

Table~\ref{tab:example-weights} lists all partial-predictor
weights after the two updates. A star denotes an
unspecified coordinate. Each displayed pair is
$(\omega_\rho,c_\rho)$; initially every such pair is $(1,1)$.

\begin{table}[htbp]
\centering
\small
\begin{tabular}{@{}lccc@{}}
\toprule
Predictor
& Bits at $(1,2,3,4,5)$
& After $a=0$
& After $a=00$\\
\midrule
$p_{E_1,2}$ & $(*,1,0,*,*)$ & $(1,1)$ & $(0,0)$\\
$p_{E_1,3}$ & $(*,0,1,*,*)$ & $(1,1)$ & $(2,1)$\\
$p_{E_2,2}$ & $(*,1,*,0,*)$ & $(1,1)$ & $(0,0)$\\
$p_{E_2,4}$ & $(*,0,*,1,*)$ & $(1,1)$ & $(2,1)$\\
$p_{E_3,1}$ & $(1,*,0,*,0)$ & $(0,0)$ & $(0,0)$\\
$p_{E_3,3}$ & $(0,*,1,*,0)$ & $(2,1)$ & $(2,1)$\\
$p_{E_3,5}$ & $(0,*,0,*,1)$ & $(2,1)$ & $(2,1)$\\
$q_{T_1,1}$ & $(0,1,*,1,*)$ & $(2,1)$ & $(0,0)$\\
$q_{T_1,2}$ & $(1,0,*,1,*)$ & $(0,0)$ & $(0,0)$\\
$q_{T_1,4}$ & $(1,1,*,0,*)$ & $(0,0)$ & $(0,0)$\\
$q_{T_2,2}$ & $(*,0,*,*,1)$ & $(1,1)$ & $(2,1)$\\
$q_{T_2,5}$ & $(*,1,*,*,0)$ & $(1,1)$ & $(0,0)$\\
$q_{T_3,3}$ & $(*,*,0,1,1)$ & $(1,1)$ & $(1,1)$\\
$q_{T_3,4}$ & $(*,*,1,0,1)$ & $(1,1)$ & $(1,1)$\\
$q_{T_3,5}$ & $(*,*,1,1,0)$ & $(1,1)$ & $(1,1)$\\
\bottomrule
\end{tabular}
\caption{Voting and classification weights after processing
the first one and two assigned bits.}
\label{tab:example-weights}
\end{table}

Both updates are common departures. Consequently, no
classification weight is multiplied by $Q$ in these
two rounds.

\subsection{The prefix $a=00$}

The prediction state is now the one in the last column
of Table~\ref{tab:example-weights}. If the prediction rule
is evaluated at the next variable, $3$, the total voting weight specifying zero
is $3$, contributed by $p_{E_3,5}$ and $q_{T_3,3}$,
with weights $2$ and $1$, respectively.
The total specifying one is $6$, contributed by
$p_{E_1,3}$, $p_{E_3,3}$, $q_{T_3,4}$, and $q_{T_3,5}$,
with weights $2,2,1,1$, respectively.
The total leaving variable $3$ unspecified is $4$,
contributed by $p_{E_2,4}$ and $q_{T_2,2}$,
each of weight $2$.
All remaining partial predictors have voting weight zero. Thus
\[
\begin{aligned}
V_0
&=3+\frac42
  +\frac14\cdot\frac14
  +\frac94\cdot\frac34
 =\frac{27}{4},\\
V_1
&=6+\frac42
  +\frac14\cdot\frac34
  +\frac94\cdot\frac14
 =\frac{35}{4}.
\end{aligned}
\]
The next preference would therefore be $\delta=1$.

The classification total is $W=9$, including the sentinel.
Among the predictors with positive classification weight,
$p_{E_3,5}$ and $q_{T_3,3}$ specify zero at variable $3$.
Hence $w=2$, and
\[
Q^2w=32>9=W.
\]
The next step would be common.

The counters after the two assigned bits are
\[
(j,M_c)=(0,0)\longrightarrow(1,1)\longrightarrow(2,2).
\]
The total voting weights provide a further check:
\[
V(0)=17,\qquad V(1)=17,\qquad V(2)=\frac{31}{2},
\]
consistent with the nonincrease established in the
voting analysis.

\paragraph{Relation to the completion tests.}
The calculations above describe the prediction state and
its updates. In the full search, child completion tests
precede evaluation of the next prediction.
At prefix $00$, the child prefix $001$ has the lower
candidate obtained by selecting $\mathcal B=\{T_1\}$:
\[
X^-(001,\{T_1\})
=\{3\}\cup\bigl(\{4,5\}\cap\{1,2,4\}\bigr)
=\{3,4\}.
\]
This is a gap. If this prefix were visited, its
child-completion loop would therefore return a gap before
a prediction at variable $3$ is needed.
\section{Summary of prediction updates}\label{app:update-summary}
This appendix summarizes the two-phase algorithm,
Algorithms~\ref{ii:alg:search}--\ref{ii:alg:update}.
The one-phase algorithm has only the voting pool and
the state in~\eqref{eq:state-vector}.
At the current variable $u$, let $\delta$ be the preferred
value and let $b$ be the value assigned by the branch
being explored. A departure means $b\ne\delta$.
All preferences and classifications are computed from
the parent state, before any update.

For the classification weights, define
\[
\widetilde c_\rho=
\begin{cases}
0,
 & u\in\dom(\rho)\text{ and }\rho(u)\ne b,\\
c_\rho,
 & \text{otherwise},
\end{cases}
\]
and
\[
\widehat c_\rho=
\begin{cases}
Q\widetilde c_\rho,
 & u\in\dom(\rho)\text{ and }\rho(u)=b,\\
\widetilde c_\rho,
 & \text{otherwise}.
\end{cases}
\]
Thus $\widetilde c_\rho$ deletes predictors contradicted
by the assigned value, whereas $\widehat c_\rho$ also
multiplies the weights of predictors specifying the
assigned value by $Q$.

\begin{table}[htbp]
\centering
\small
\renewcommand{\arraystretch}{1.4}
\begin{tabular}{@{}llll@{}}
\toprule
\multicolumn{4}{c}{\textbf{Phase I}}\\
\midrule
Step type
& Voting weights
& Classification weights
& Counter increments\\
\midrule
Common, $b=\delta$
& unchanged
& $c_\rho\gets\widetilde c_\rho$
& $j\gets j+1$\\

Common, $b\ne\delta$
& $\omega_e\gets2\pi_{e,u}(b)\omega_e$
& $c_\rho\gets\widetilde c_\rho$
& $j\gets j+1$, $M_c\gets M_c+1$\\

Rare, $b=\delta$
& unchanged
& $c_\rho\gets\widetilde c_\rho$
& none\\

Rare, $b\ne\delta$
& $\omega_e\gets2\pi_{e,u}(b)\omega_e$
& $c_\rho\gets\widehat c_\rho$
& $n_b\gets n_b+1$\\
\bottomrule
\end{tabular}
\caption{Phase-I updates. Unlisted counters remain
unchanged. The classification sentinel always retains
weight one.}
\label{tab:phase1-updates}
\end{table}

Initially, every voting and classification weight is one,
and $n_0=n_1=j=M_c=0$.
If a rare departure makes $n_b=k$, complete all updates
in the corresponding table row and end phase~I.
Set the switch sign to $s=b$.
Initialize every phase-II weight to $z_e=1$ and set
$A=C=0$. Phase~II begins at the next variable.

In phase~II, an uncertain round has preference
$\delta=s$; a confident round prefers the value with
larger mixture probability.

\begin{table}[htbp]
\centering
\small
\renewcommand{\arraystretch}{1.4}
\begin{tabular}{@{}lll@{}}
\toprule
\multicolumn{3}{c}{\textbf{Phase II}}\\
\midrule
Round type
& Full-predictor weights
& Counter increments\\
\midrule
Uncertain, either assigned value
& $z_e\gets z_e q_{e,u}(b)$
& $A\gets A+1$\\

Confident, $b=\delta$
& unchanged
& none\\

Confident, $b\ne\delta$
& $z_e\gets z_e q_{e,u}(b)$
& $C\gets C+1$\\
\bottomrule
\end{tabular}
\caption{Phase-II updates. All phase-I weights and
counters remain frozen. Unlisted counters remain
unchanged.}
\label{tab:phase2-updates}
\end{table}

Every weight update in a table row is applied
simultaneously to all predictors in the corresponding
pool, using their weights before that step.
The same rules apply when the assigned value is
prescribed by $\CC$.

\subsection{Prediction state and terminology}\label{app:state-terminology}
The two-phase state $\Sigma^\star$, its components, and its
initial value $\Sigma^\star_0$ are defined in
Subsection~\ref{ii:state}, specifically
\eqref{ii:state-vector}--\eqref{ii:initial-state}.
The switch initialization and frozen components are
specified in Algorithm~\ref{ii:alg:update}. The collection
$\CC$ is a separate fixed argument, not a state component.

\paragraph{The path used only in the analysis.}
The two-phase canonical feasible path is defined in
Section~\ref{ii:structural-section}. Its departures are
forced because its preferred child is taken whenever
feasible. Departures on arbitrary explored histories
need not be forced.

Table~\ref{tab:terminology} summarizes the step classifications
and the terminology used by the recursive subroutine and its analysis.
\begin{table}[htbp]
\centering
\small
\renewcommand{\arraystretch}{1.4}
\begin{tabular}{
  @{}p{0.20\linewidth}
     p{0.14\linewidth}
     p{0.58\linewidth}@{}}
\toprule
Term & Scope & Defining condition or meaning\\
\midrule

Current variable
& Both phases
& $u=u_{|a|+1}$, the next variable after prefix $a$.\\

Assigned value
& Both phases
& $b\in\{0,1\}$, the value assigned to $u$ by the
  branch being explored.\\

Preference
& Both phases
& $\delta\in\{0,1\}$, computed from the parent state
  before assigning a value to $u$.\\

Departure
& Both phases
& $b\ne\delta$. Its sign is the assigned value $b$.\\

Nondeparture
& Both phases
& $b=\delta$.\\

Rare step
& Phase I
& $Q^2w\le W$.\\

Common step
& Phase I
& $Q^2w>W$.\\

Rare departure
& Phase I
& $Q^2w\le W$ and $b\ne\delta$.
  It increments $n_b$.\\

Common departure
& Phase I
& $Q^2w>W$ and $b\ne\delta$.
  It increments $j$ and $M_c$.\\

Common-step ordinal
& Phase I
& The position of a common step among all common
  phase-I steps; equivalently, the value of $j$
  after counting that step.\\

Switch
& End of phase I
& A rare departure makes $n_b=k$.
  Its assigned value becomes the switch sign $s=b$.\\

Uncertain round
& Phase II
& $p(0)\ge\gamma$ and $p(1)\ge\gamma$.
  Its preference is $\delta=s$.\\

Confident round
& Phase II
& $\min\{p(0),p(1)\}<\gamma$.
  Its preference is the unique value with larger
  mixture probability.\\

Confident departure
& Phase II
& The round is confident and $b\ne\delta$;
  consequently, $p(b)<\gamma$.\\

Phase-II update
& Phase II
& The round is uncertain or is a confident departure.
  On precisely these rounds,
  $z_e\gets z_e q_{e,u}(b)$ for every full predictor $e$.\\

Forced decision
& Canonical path
& A departure on the canonical feasible path.
  The preferred child has no gap extension, so the
  path takes the opposite value.\\

\bottomrule
\end{tabular}
\caption{Terminology and defining conditions.
Here $W$ is the total classification-pool weight,
including the sentinel, and $w$ is the classification
weight of partial predictors specifying $1-\delta$
at $u$. All classifications use the state before
the current assignment.}
\label{tab:terminology}
\end{table}

\end{document}